\documentclass[11pt,a4paper]{article}
\usepackage[margin=25mm,top=23mm,bottom=25mm]{geometry}
\usepackage[T1]{fontenc}
\usepackage[tt=false]{libertine}
\usepackage{mathtools,amsthm}
\usepackage[libertine]{newtxmath}
\usepackage{microtype,graphicx,xcolor,booktabs,accsupp}
\usepackage[numbers,sort&compress]{natbib}
\usepackage{xurl}
\usepackage[colorlinks,linkcolor=headcolor,citecolor=headcolor,urlcolor=headcolor]{hyperref}
\usepackage{calc}
\usepackage{dcolumn}
\usepackage{enumitem}
\usepackage{subcaption}

\definecolor{headcolor}{RGB}{24,42,74}
\definecolor{findingbg}{RGB}{245,248,252}
\definecolor{findingbar}{RGB}{30,78,133}
\definecolor{findingborder}{RGB}{202,216,232}

\newcolumntype{L}[1]{>{\raggedright\hspace{0pt}\arraybackslash}p{#1}}
\newcolumntype{R}[1]{>{\raggedright\hspace{0pt}\arraybackslash}p{#1}}
\newcolumntype{M}[1]{>{\centering\hspace{0pt}\arraybackslash}p{#1}}

\newsavebox{\findingboxsave}
\newenvironment{findingbox}[1]{%
  \ifvmode\leavevmode\fi\par\vskip 4pt
  \def\findingboxtitle{#1}%
  \begin{lrbox}{\findingboxsave}%
  \begin{minipage}{\dimexpr\linewidth-18.8pt\relax}%
  \rule{0pt}{2.3ex}\small\textbf{\color{headcolor}\findingboxtitle.}\enspace\ignorespaces
}{%
  \rule[-0.9ex]{0pt}{0pt}%
  \end{minipage}%
  \end{lrbox}%
  \noindent
  {\setlength{\fboxsep}{0pt}\setlength{\fboxrule}{0.45pt}%
   \fcolorbox{findingborder}{findingbg}{%
     \textcolor{findingbar}{\vrule width 2.8pt}%
     \kern 7pt%
     \usebox{\findingboxsave}%
     \kern 7pt%
   }}%
  \par\vskip 5pt
}

\theoremstyle{definition}
\newtheorem{definition}{Definition}[section]



\newcommand{\sourcecfg}{\mathcal{S}}
\newcommand{\targetcfg}{\mathcal{T}}
\newcommand{\gain}{\Delta}
\newcommand{\adaptbudget}{B_{\mathrm{adapt}}}

\hypersetup{
  pdftitle={Harness Transferability in LLM Agents: What Transfers, Across What, and How Should We Measure It?},
  pdfauthor={Qi Liu, Yao Yu, Yulin Wang, Xiaoyang Yuan, Zhi Huang, Bangjie Deng, Xiaoxuan Lu, Jiayue Meng, Yuhong Kan, Haoming Chen, Chengge Wen, Zhenda Li, Renee Jia, Liying Liang},
  pdfkeywords={Agentic software engineering, agent harness, harness transferability, interactive LLM agents, software reuse, empirical software engineering, fair-transfer evaluation protocol}
}

\begin{document}
\begin{center}
{\LARGE\bfseries Harness Transferability in LLM Agents:\par}
{\fontsize{15}{18}\selectfont\bfseries What Transfers, Across What, and How Should We Measure It?\par}
\vspace{8pt}

{\normalsize
Qi~Liu\textsuperscript{*}, Yao~Yu, Yulin~Wang, Xiaoyang~Yuan, Zhi~Huang, Bangjie~Deng, Xiaoxuan~Lu,\\[2pt]
Jiayue~Meng, Yuhong~Kan, Haoming~Chen, Chengge~Wen, Zhenda~Li, Renee~Jia, and~Liying~Liang\par}
\vspace{5pt}
{\small\textsuperscript{*}Corresponding author\enspace
\href{mailto:qizailiu2024@gmail.com}{\nolinkurl{qizailiu2024@gmail.com}}\par}
\end{center}

\begin{abstract}
When developers replace the language model in an agent, which parts of the surrounding software, or harness, are worth keeping? To distinguish the benefits of reuse from those of further development, we examined the comparisons reported in 35 studies. Seventeen studies provided 22 comparisons in a new setting. In 15 of these, the transferred harness or component remained unchanged. In two studies of coding agents, transferring a complete harness across model families improved task success by 3.4 to 10.1 percentage points over the initial configuration. Neither study isolated the contributions of individual tools or middleware on the new models. Paired comparisons in three other studies show how the choice of baseline affects the case for reuse. For video agents, reuse improved accuracy over the initial configuration in five of six planner transfers but fell short of a harness developed for the receiving planner in all six. In a study spanning four domains, adapting a transferred harness outperformed independent development in one domain. When the optimizer also inherited and updated the search history, reuse performed better in all four. We propose FT-Eval to compare these strategies under matched adaptation and inference budgets.
\end{abstract}

\section{Introduction}\label{sec:introduction}

When a software engineering agent fails a test, it may inspect another
file, revise its patch, or abandon the attempt. The language model can
choose among these actions only if the surrounding software exposes them.
That software also decides which diagnostics reach the model and when
another attempt is allowed \citep{SWEbench,SWEagent,OpenHands,ZhangAutoCodeRover2024,BouzeniaRepairAgent2025}.
Together, these mechanisms form the \emph{harness} of a large language
model (LLM) agent. When the model is replaced, the
developer must decide which of these mechanisms to carry forward.

Consider a developer who wants to keep the tools but replace the
middleware. In Agentic Harness Engineering (AHE), changing the tools
alone improved task success on Terminal-Bench~2 by $3.3$ percentage
points, and changing the middleware alone improved it by $2.2$ points
\citep{AHE}. Both estimates come from the model used during development.
On three other model families, the authors tested the complete harness
and observed gains of $5.1$ to $10.1$ points. These results leave the developer
without an estimate of how much the tools alone would contribute on
any of the three.

Even when the whole harness is available, the case for keeping it
depends on what the team could develop in its place. In a study of
long-video agents, moving a harness from one planner to another raised
accuracy on the receiving planner from $22.8\%$ to $41.9\%$. A harness
developed for that planner reached $51.1\%$ \citep[Table~2a]{MoHA}.
Immediate reuse captures much of the improvement. The decision to
invest in a replacement turns on the value of the remaining $9.2$
points relative to the cost of development.

This choice arises across command lines, desktop applications, and
specialized tool environments \citep{TerminalBench,OSWorld,MialonGAIA2023}.
Even with a fixed model, the action interface, context selection, and
control flow affect both success and inference cost
\citep{SWEagent,XiaAgentless2024,ScaffoldEffect,HarnessBench,KapoorAgentsThatMatter2024}.
A new model may interpret a diagnostic differently, and a new repository
may expose a different set of failures \citep{ChenZahariaZou2024,KeEvoHarnessBench2026}.
A verification routine can therefore remain executable while its
contribution to task success changes.

Existing surveys of LLMs in software engineering organize evidence by
development task, agent role, and stage of the software lifecycle
\citep{HouLLM4SE2024,HeMAS4SE2025,LiuAgents4SE2026}. Surveys of agent
architectures and self-improvement examine how agents coordinate memory,
reasoning, and action and how these capabilities evolve with experience
\citep{WangSurveyAgents2024,CoALA,SelfEvolvingAgents}. Recent work on
harness design makes the division of responsibility between the model
and its surrounding software explicit \citep{CMUYaleETCLOVG,ModelHarnessLens}.
These accounts identify functions shared by many systems. The prevalence
of verification across agents, however, provides little evidence that a
particular verifier retains its value when deployed elsewhere.

The same ambiguity arises when an optimizer finds a good configuration
for each model through separate searches
\citep{KapoorAgentsThatMatter2024,RethinkingHE}. To estimate what
the starting harness contributed, we need to know how well the
optimizer would have done with the same resources and no access to it.

Our unit of analysis is the \emph{source--target comparison}. The
source is the setting in which developers selected an artifact, and
the target is where they assess its value. We define \emph{harness
transferability} as the extent to which an intervention retains its
advantage over a matched baseline after a change in deployment
conditions, given a specified adaptation budget. A more capable model
may solve more tasks with both harnesses while gaining less from the
intervention.

Following guidelines for secondary studies in software engineering
\citep{KitchenhamCharters2007,RalphEmpiricalStandards2021}, we assess
what 35 studies of software engineering and interactive agents report
about transfer. Three other studies allow us to compare both directions
of a model change or two development strategies on the same target.
Studies of parameter updates enter the review when they examine
how those updates interact with changes to the harness. Four research questions guide the synthesis.

\begin{enumerate}[label=\textbf{RQ\arabic*.},leftmargin=3.2em,
                   labelsep=0.6em,topsep=5pt,itemsep=4pt,parsep=0pt]
    \item How can we characterize a transfer claim in terms of the artifact
    reused, the change in deployment conditions, and the adaptation
    permitted at the target?
    \item Which artifacts retain an advantage across models, tasks, or
    environments, and when does reuse lead to a loss in performance?
    \item What do existing evaluations report, and which controls distinguish
    the benefit of reuse from the effects of additional search or inference?
    \item Which design choices could mitigate recurring failures, and where
    is further evidence needed to assess their effectiveness?
\end{enumerate}

Sections~\ref{sec:foundations} and~\ref{sec:taxonomy} distinguish what
a component does from what an experiment can establish about it.
Of the 46 records we extracted from 21 studies, 22 compare interventions
at a target. Fifteen of these keep the transferred artifact fixed.
Section~\ref{sec:empirical} examines why gains can vary across
repositories on the same benchmark \citep{HarnessCompass} and why
reversing the direction of transfer can reverse a gain.

For teams with time to adapt a harness, the history of its development
may itself be worth keeping. In one four-domain study, ten rounds of
search from a transferred harness outperformed independent development
in one domain. When the optimizer could consult and update the earlier
search history, it outperformed independent development in all four
\citep{SelfImprovementMemory}. This comparison motivates \emph{FT-Eval},
a protocol for estimating the value of reuse under matched adaptation
and inference budgets (Section~\ref{sec:measuring}).
The final sections examine how to isolate the design decisions responsible
for a gain (Section~\ref{sec:implications}) and test whether their benefits
and safeguards persist across interfaces and releases
(Section~\ref{sec:agenda}).


\section{Foundations and Review Methodology}\label{sec:foundations}

Changing a test suite alters the problems an agent must solve.
Changing how the agent receives a failed test's output alters the
software it uses to solve them. Both can change the final score.
To attribute a difference to the harness, we first need to locate
the boundary between the agent and the system that evaluates it.

\subsection{The Agent Harness}
\label{sec:what-is-harness}\label{sec:harness-genealogy}

In software testing, a harness supplies inputs to a unit under test and
records its outputs \citep{IEEE610}. Benchmark frameworks retain this
meaning when they provision environments, enforce limits, and score
language models or agents \citep{LiangHELM2022,TerminalBench,HAL}.
Agent research also uses \emph{scaffold} for the software that acts
alongside the model \citep{Kinniment2023METR}. Examples include the
command interface of SWE-agent, the code search routines in AutoCodeRover,
and the control loop in RepairAgent
\citep{SWEagent,ZhangAutoCodeRover2024,BouzeniaRepairAgent2025}.
A benchmark can evaluate several such agents using the same runner.

Descriptions of the agent harness range from the code that selects
information for a model to the entire runtime surrounding it
\citep{MetaHarness,HarnessBench,BarbasteAnatomy2026,MengHarnessSurvey}.
For transfer studies, an important property is that the implementation
can be changed independently of the model weights.

\begin{definition}[Agent harness]\label{def:harness}
An \emph{agent harness} $\mathcal{H}$ is a program external to the model
$M$ that assembles observations, interprets and executes actions, and
controls the progression and termination of an episode. Its implementation
and configuration can be inspected, versioned, and replaced independently
of $M$.
\end{definition}

A prompt, a tool, or a memory store may change the behavior of the
agent without controlling the loop \citep{ModelHarnessLens}. We treat
each as a component. A declarative program interpreted by a shared
runtime can specify the entire loop \citep{PanNLAH2026}. This distinction
allows comparisons across software written in different forms.

\subsubsection{Functional responsibilities}
\label{sec:etclovg}

\begin{figure}[htbp]
\centering
\BeginAccSupp{method=escape,Alt={Architectural diagram showing a seven-layer agent harness mediating between a frozen LLM backbone and an external task-environment pair, grouped into four structural-core layers (execution loop, tool interface, context/memory, lifecycle/orchestration) and three control-and-assurance layers (observability, verification/recovery, governance/security), with an outer generator loop.}}%
\includegraphics[width=\linewidth]{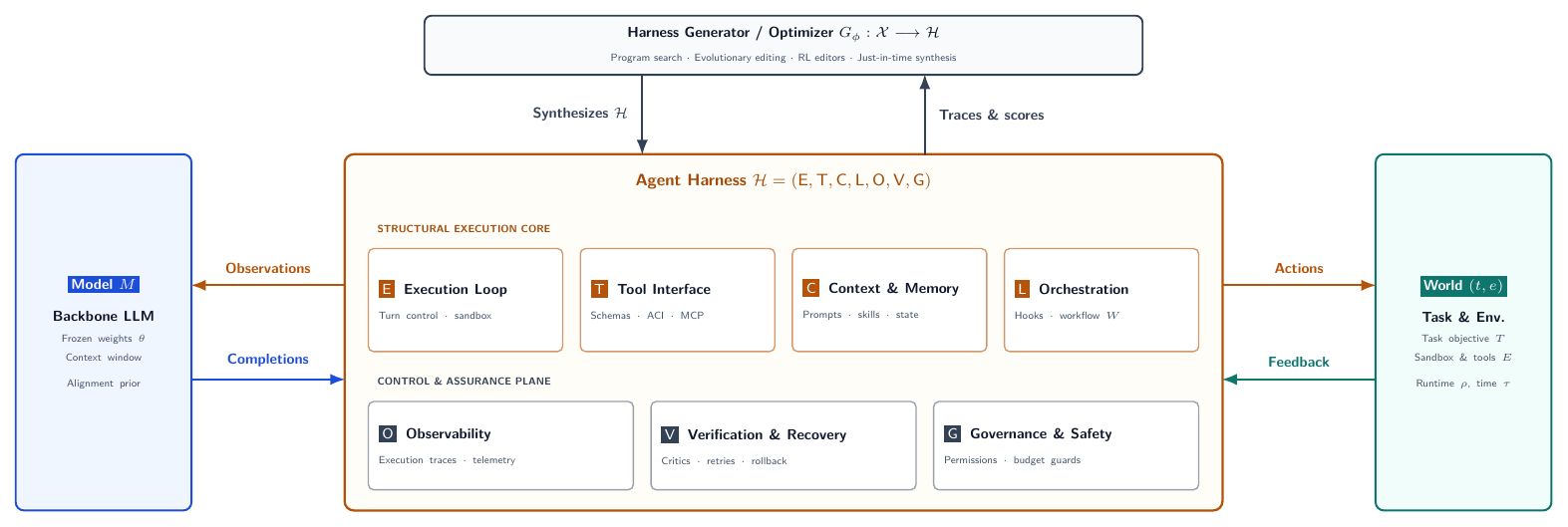}\EndAccSupp{}
\caption{\textbf{The agent and its harness.} The inner loop connects
model decisions to the environment. The outer loop designs or selects
the harness. Reusing the outer procedure can yield a different program
for each target.}
\label{fig:harness-anatomy}
\end{figure}

Architectural studies differ in how they group execution, state, and
control \citep{CMUYaleETCLOVG,MengHarnessSurvey,ModelHarnessLens,BarbasteAnatomy2026}.
We adopt the seven responsibilities of \citet{CMUYaleETCLOVG} to describe
the role of an intervention (Figure~\ref{fig:harness-anatomy}).
\begin{equation}
\label{eq:etclovg}
\mathcal{H}=(\mathsf{E},\mathsf{T},\mathsf{C},\mathsf{L},\mathsf{O},\mathsf{V},\mathsf{G}).
\end{equation}
The execution loop ($\mathsf{E}$) calls tools ($\mathsf{T}$), updates
context ($\mathsf{C}$), and coordinates the lifecycle of subtasks
($\mathsf{L}$). Observability ($\mathsf{O}$) makes these steps inspectable.
Verification ($\mathsf{V}$) checks results and supports recovery, while
governance ($\mathsf{G}$) enforces permissions and resource limits. A single module can serve several responsibilities.
For example, a test wrapper may both record the command and decide
whether the agent can retry. Table~\ref{tab:etclovg-crosswalk} relates
the functional descriptions in prior work to the units of software that
experiments can isolate.

\begin{table}[htbp]
\centering
\caption{\textbf{Functional responsibilities and their implementations.}
The first column follows \citet{CMUYaleETCLOVG}. The next three align
the descriptions in \citet{MengHarnessSurvey}, \citet{ModelHarnessLens},
and \citet{BarbasteAnatomy2026}. The final columns give typical artifact
boundaries (Section~\ref{sec:what-transfers}) and representations.}
\label{tab:etclovg-crosswalk}
{\scriptsize
\setlength{\tabcolsep}{3.5pt}
\begin{tabular}{@{}R{0.19\linewidth}R{0.17\linewidth}R{0.15\linewidth}R{0.20\linewidth}R{0.09\linewidth}R{0.11\linewidth}@{}}
\toprule
\textbf{Layer} & \textbf{Meng et al.\ six-tuple} & \textbf{Guo et al.\ responsibility} & \textbf{Barbaste et al.\ subsystem} & \textbf{Granul.} & \textbf{Repr.} \\
\midrule
$\mathsf{E}$ execution loop \& env.\ binding & execution loop & control; observation & agent loop; LLM integration & L3, L6 & code \\
$\mathsf{T}$ tool interface \& protocol & tool registry & action & tools \& actions; extensibility (MCP) & L2 & schema, code \\
$\mathsf{C}$ context \& memory & context manager; state store & context; state & memory \& context & L0--L1, L4 & prose, data \\
$\mathsf{L}$ lifecycle \& orchestration & lifecycle hooks & control & orchestration; extensibility (hooks, plug-ins) & L3, L5 & code \\
$\mathsf{O}$ observability & lifecycle hooks (logging, telemetry) & --- & LLM integration (caching, routing) & L3 & code \\
$\mathsf{V}$ verification \& recovery & evaluation interface & verification & --- & L3 & code, tests \\
$\mathsf{G}$ governance \& security & lifecycle hooks (auth, policy) & --- & safety \& permissions & L3 & code, policy \\
\bottomrule
\end{tabular}}
\end{table}

\subsubsection{System boundaries}
\label{sec:harness-boundaries}

The model $M$ may be a single executor or a set of models to which the
harness routes subtasks \citep{KapoorAgentsThatMatter2024,ModelHarnessLens}.
Changing the routing rule alters the software. Updating the weights
on trajectories collected under that rule can also change how strongly
the model depends on it \citep{HarnessDrift}. Separating the two changes
helps identify which assets can be repaired directly \citep{YuanDAAF2026}.

The task distribution $T$ specifies the problems and their grading criteria.
The execution environment $E$ supplies the operating system, services,
and tools. The harness adapter $\mathsf{E}$ connects the model to that
environment. A framework such as AutoGen may host several different
adapters \citep{WuAutoGen2023}. Switching frameworks can therefore require
a port even when the intended behavior stays fixed. Changes to the benchmark
runner can also affect measured performance \citep{KapoorAgentsThatMatter2024}
and must be recorded separately.

\subsection{Harness Transferability}
\label{sec:what-is-transferability}

\begin{figure}[htbp]
\centering
\BeginAccSupp{method=escape,Alt={Schematic diagram of a harness transfer claim moving from source configuration S to target configuration T along shift axis set A, separating compatibility porting cost from target adaptation budget and showing target gain, retention ratio, and reuse value.}}%
\includegraphics[width=0.95\linewidth]{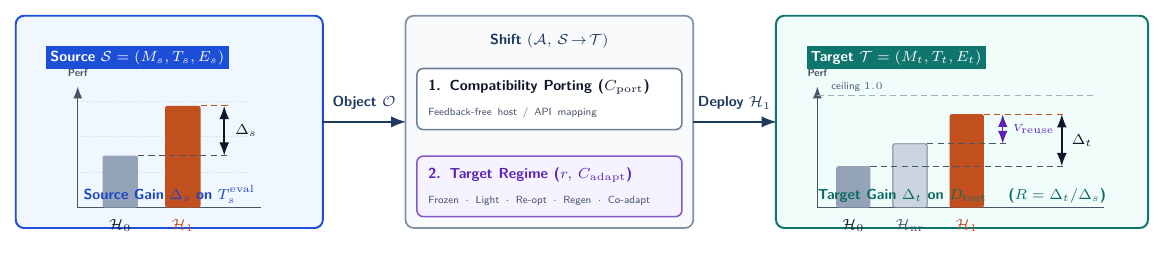}\EndAccSupp{}
\caption{\textbf{From source selection to target evaluation.}
A compatibility change allows an artifact to run. An edit chosen using
target performance introduces adaptation. When adaptation is permitted,
estimating the value of the source artifact requires a second comparison
with independent development at the same budget.}
\label{fig:transfer-schematic}
\end{figure}

The source is the setting in which developers designed or selected the
harness. The target is where they intend to reuse it. We describe each
setting by its model, task distribution, and environment,
\begin{equation}
\label{eq:source-target}
\sourcecfg=(M_s,T_s,E_s),\qquad \targetcfg=(M_t,T_t,E_t).
\end{equation}
A transfer comparison changes at least one deployment condition, such
as the model, task distribution, or runtime.
Within each setting, the relevant contrast is between the intervention
$\mathcal{H}_1$ and the baseline $\mathcal{H}_0$ on the same tasks.
We denote their performance differences at the source and target by
$\gain_s$ and $\gain_t$ (Figure~\ref{fig:transfer-schematic}). The target
gain measures the advantage on the receiving system. The fraction of the source advantage
retained is meaningful only when the gains are comparable and the source
estimate is sufficiently precise (Section~\ref{sec:retention-ratio}).

\phantomsection\label{sec:agents-and-families}
Development also determines the family $\mathcal{F}$ of harnesses that
can be considered. Search over workflow graphs, updates to a runtime policy,
and revision of verbal instructions allow different kinds of changes
\citep{ADAS,MetaHarness,HarnessR1,ShinnReflexion2023}. A generator may
perform well in several settings even when it selects a different
program for each one \citep{JITAgent,HarnessDev}. We therefore specify
which artifact enters the target and which changes the developer can
make there.

\subsection{Related Concepts and Prior Surveys}
\label{sec:related-concepts}

Two experiments can use the same agent and benchmark yet address
different questions. The distinction depends on what varies and which
baseline is evaluated alongside the intervention
(Table~\ref{tab:related-concepts}).

\begin{table}[htbp]
\centering
\caption{\textbf{Transferability and six neighboring concepts.} Each concept
fixes and varies different components of $(M,\mathcal{H},T,E)$. Only
transferability holds an intervention contrast $(\mathcal{H}_1\text{ vs.\ }\mathcal{H}_0)$
fixed while shifting the deployment configuration under a stated adaptation
budget.}
\label{tab:related-concepts}
{\scriptsize
\setlength{\tabcolsep}{4pt}
\begin{tabular}{@{}R{0.16\linewidth}R{0.15\linewidth}R{0.18\linewidth}R{0.28\linewidth}R{0.15\linewidth}@{}}
\toprule
\textbf{Concept} & \textbf{Held fixed} & \textbf{Varies} & \textbf{Question} & \textbf{Representative sources} \\
\midrule
In-distribution generalization & $M,\mathcal{H},E$; task population & unseen instances of the same population & Does the gain hold on instances excluded from optimization? & \citep{RethinkingHE,MetaHarness} \\
Robustness & $M,\mathcal{H},T,E$ & nuisance perturbations of inputs or interfaces & Is performance stable under paraphrase, reordering, or renaming? & \citep{Sclar2024,AgentReliability,SetShifting} \\
Distribution shift & learner $(M,\mathcal{H})$ & data-generating distribution (covariate, concept) & Does absolute accuracy degrade when the population shifts? & \citep{QuinoneroCandela2009,Koh2021WILDS} \\
Harness sensitivity & $M,T,E$ & $\mathcal{H}$ across candidate scaffolds & How strongly does scaffold choice move a fixed model's score? & \citep{HAL,HarnessBench,ScaffoldEffect} \\
Portability & intended behavior & runtime, framework, or host substrate & Can the artifact execute on a new substrate without rewriting? & \citep{ISO25010,ChenSkVM2026} \\
Adaptation & shift $\sourcecfg\to\targetcfg$ & target-side budget $\adaptbudget$ & How much target work is required to realize a target gain? & \citep{TaylorStone2009,YangBetterHarnesses2026} \\
\textbf{Transferability} & $\mathcal{H}_1$ vs.\ $\mathcal{H}_0$ & configuration $(M,T,E)$ along axis set $\mathcal{A}$ & Does $\mathcal{H}_1$'s advantage over $\mathcal{H}_0$ persist at $\targetcfg$ under $\adaptbudget$? & this survey; \citep{PanYangTransferLearning,Yosinski2014} \\
\bottomrule
\end{tabular}}
\end{table}

\paragraph{Operational distinctions.}
A test on fresh tasks drawn from the same population measures
\emph{in-distribution generalization} ($\mathrm{A0}$). The $0.6$~pp mean
gain in \citet{RethinkingHE} is such a result. AHE's cross-family tests
change the model and therefore address a different question \citep{AHE}.
A \emph{robustness} test perturbs input wording or presentation
\citep{Sclar2024,SetShifting}. A study of \emph{distribution shift} may
track a fixed system's absolute accuracy as its inputs change over time
\citep{QuinoneroCandela2009,Gama2014}. In a transfer test, we also need to
know how the baseline fares under the same change.

\emph{Harness sensitivity} describes the spread in scores when a model uses
different scaffolds in a single setting \citep{HAL,HarnessBench,ScaffoldEffect}.
\emph{Portability} asks whether the code runs in a new environment
\citep{ISO25010,ChenSkVM2026}. A successful port is a prerequisite for
cross-runtime transfer ($\mathrm{A5}''$), but the ported system may still
underperform the baseline. \emph{Adaptation} accounts for the work spent
improving its behavior at the target \citep{YangBetterHarnesses2026}.

Transfer learning
relates the object carried forward to the change in distribution
\citep{PanYangTransferLearning,QuinoneroCandela2009,Yosinski2014} and
examines when reuse causes harm \citep{ZhangNegativeTransfer2022}.
Studies of prompt transfer and model drift show why an instruction can
depend on the model that interprets it
\citep{Lester2021,PromptTuningTransfer,ChenZahariaZou2024}.
In reinforcement learning, exposure to varied dynamics during training
can affect performance after deployment \citep{TaylorStone2009,Tobin2017}.
For agents, training on interactions can change which parts of the
external control loop remain useful \citep{ZengAgentTuning2023,HarnessDrift}.

In neural architecture search, a study can transfer an architecture selected on a proxy task
\citep{ZophNASNet2018} or compare search procedures under controlled
budgets \citep{YangNASHard2020,LindauerHutter2020}. The same distinction
arises when an optimizer constructs an agent workflow. A comparison of
optimizers needs to account for the alternatives each was allowed to try
\citep{RethinkingHE}.

\paragraph{Scope of existing surveys.}
The unit of analysis determines which aspects of reuse a survey can
characterize. Software engineering surveys describe applications and
agent roles \citep{HouLLM4SE2024,HeMAS4SE2025,LiuAgents4SE2026}. Work on
language agents \citep{CoALA,WangSurveyAgents2024} and harness architecture
\citep{MengHarnessSurvey,CMUYaleETCLOVG,CodeAsHarness,ModelHarnessLens,BarbasteAnatomy2026}
identifies the responsibilities of individual components. Surveys of
self-improvement \citep{SelfEvolvingAgents} and evaluation
\citep{EvalLLMAgents,AgentReliability} examine how systems change and how
their behavior is assessed. Work on agent distillation traces how
knowledge passes between models, external artifacts, and harnesses
\citep{AgentDistillationSurvey}. A developer deciding whether to keep
a particular artifact must also identify what would replace it.
As Table~\ref{tab:survey-landscape} illustrates,
these perspectives provide complementary information about a transfer
claim. Comparing claims further requires identifying the artifact held
fixed, the conditions varied, and the feedback available at the target.

\begin{table}[htbp]
\centering
\caption{\textbf{How related surveys organize evidence.} The final
column describes the role of transfer in each framework. Our review
compares reported contrasts within their original settings because the
tasks, baselines, and outcome measures vary across studies.}
\label{tab:survey-landscape}
{\scriptsize
\setlength{\tabcolsep}{4pt}
\begin{tabular}{@{}R{0.27\linewidth}R{0.15\linewidth}R{0.21\linewidth}R{0.15\linewidth}R{0.14\linewidth}@{}}
\toprule
\textbf{Representative Work} & \textbf{Primary Object} & \textbf{Organizing Lens} & \textbf{Empirical Depth} & \textbf{Transferability} \\
\midrule
\citet{HouLLM4SE2024}; \citet{HeMAS4SE2025}; \citet{LiuAgents4SE2026} & LLMs \& agents for SE & SE lifecycle, multi-agent roles & SLR / survey (ACM TOSEM) & not a focus \\
\citet{CoALA}; \citet{WangSurveyAgents2024} & language agents & cognitive memory/action modules & descriptive & not a focus \\
\citet{MengHarnessSurvey} & agent harness & six-tuple completeness matrix & cross-cutting (23 systems) & not a focus \\
\citet{CMUYaleETCLOVG} & agent harness & seven ETCLOVG layers & cross-cutting (170+ projects) & adjacent (coupling) \\
\citet{CodeAsHarness} & code as harness & interface / mechanism / scaling & descriptive & adjacent (regression-free) \\
\citet{ModelHarnessLens} & model + harness & four paradigms; six runtime roles & cross-cutting & adjacent (generalization) \\
\citet{BarbasteAnatomy2026} & coding harnesses & source-code anatomy & cross-cutting (11 systems) & adjacent (provider coupling) \\
\citet{SelfEvolvingAgents} & self-evolving agents & what / when / how to evolve & descriptive (TMLR) & not a focus \\
\citet{EvalLLMAgents} & agent evaluation & benchmarks \& evaluation process & descriptive (ACL) & not a focus \\
\citet{AgentReliability} & agent reliability & consistency, robustness, safety & meta-analytic (15 models) & not a focus \\
\textbf{This survey} & harness transferability & object $\times$ shift $\times$ regime & quantitative synthesis (46 records) & \textbf{primary} \\
\bottomrule
\end{tabular}}
\end{table}

\subsection{Study Selection and Evidence Extraction}
\label{sec:evidence-tiers}\label{sec:literature-collection}

We examine how often studies document the controls needed to interpret
a transfer result. A separate analysis of paired comparisons asks
whether changing the control reverses the conclusion for a given target.

\begin{figure}[htbp]
\centering
\BeginAccSupp{method=escape,Alt={PRISMA-style literature screening flowchart showing database identification across 2025-2026 harness/scaffold sweeps (640 records) and 2023-2024 pre-harness queries (14,653 deduplicated records), manual screening of 111 early candidates and checks of 61 later abstracts, full-text eligibility screening of 45 studies against criteria A1 through A4, exclusion of 10 studies, and final inclusion of 35 studies split into 21 Tier-1 studies (46 coded records) and 14 Tier-2 studies.}}%
\includegraphics[width=0.94\linewidth]{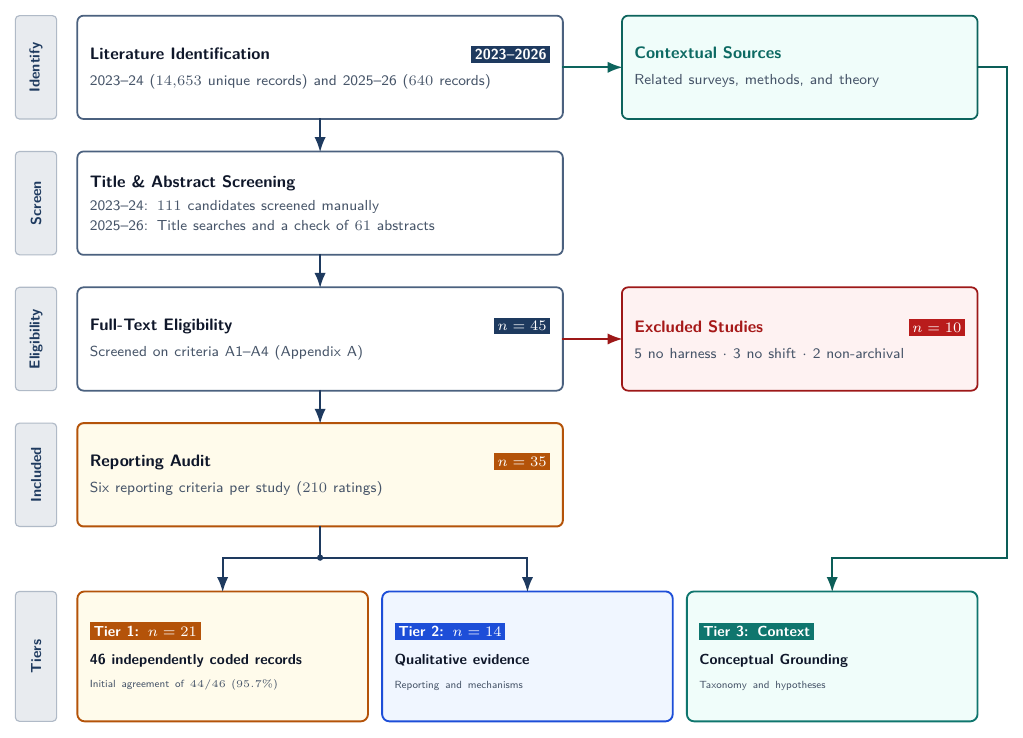}\EndAccSupp{}
\caption{\textbf{Study selection for the reporting audit and transfer matrix.}
All 35 studies contribute to the audit. The 21 Tier~1 studies
supply the 46 records used to characterize the evidence.
The labels A1--A4 in this diagram refer to the screening criteria in
Appendix~\ref{app-tier1}.}
\label{fig:corpus-flow}
\end{figure}

\paragraph{Selection for the reporting audit.}
We combined database searches with backward and forward citation
searches \citep{KitchenhamCharters2007,RalphEmpiricalStandards2021,WohlinSnowballing2014}.
Figure~\ref{fig:corpus-flow} summarizes identification, screening
and eligibility using the stages of PRISMA~2020 \citep{PRISMA2020}. Appendix~\ref{app:search-strategy}
specifies the search periods, queries, and eligibility criteria.

The terminology used to describe agent software changed over the
review period. For 2025--2026, we paired terms for harnesses, scaffolds,
middleware, and workflows with terms for generalization and transfer.
For 2023--2024, searches for agent interfaces, automated agent design,
and prompt optimization identified five studies of workflow and prompt
reuse \citep{ADAS,AFlow,PE2PromptEngineer2023,BattleGollapudi2024,UPRISE2023}.
Sources included arXiv, OpenReview, conference proceedings, and the ACL
Anthology. OpenAlex and Semantic Scholar provided further coverage of
software engineering venues. We also checked coverage of transfer across programming languages,
scientific tasks, and successive task distributions
\citep{YangOneRecipe2026,GuptaNoSuperiorHarness2026,KangHCL2026}.

Of 45 papers assessed in full, ten failed the intervention, shift, or
availability criteria. We assessed reporting in the remaining 35.
From 21 of these studies (Tier~1), we extracted 46 experimental
records (Appendix~\ref{app:matrix}). For the other 14 (Tier~2), we
examined how the systems worked and what the authors reported. The
available information did not support a matched comparison of source,
target, and baseline
\citep{SelfHarness,KeEvoHarnessBench2026,PromptAgent2023}. We draw on
architectural and methodological work for context (Tier~3).

Seventeen of the 21 Tier~1 papers supply target comparisons. The other
four help distinguish reuse from related effects. HarnessX and
RethinkingHE optimize separately within settings, Multi-Harness RL
examines policy effects, and ScaffoldEffect compares existing scaffolds
\citep{HarnessX,RethinkingHE,MultiHarnessRL,ScaffoldEffect}. Their
records serve as controls or diagnostics.

\paragraph{Coding and agreement.}
Two annotators independently coded the 46 Tier~1 records
(Appendix~\ref{app:coding-schema}). In the initial coding, they agreed
on all four primary fields (object, shift, regime, and target gain) for
44 of 46 records ($95.7\%$). A third reviewer resolved the two disagreements.
We marked values as \texttt{NR} when authors omitted them or reported
them only in plots without exact values.

We assessed reporting separately for each study. For each of the six
dimensions, we recorded the evidence for our rating and its location in
the paper. Appendix~\ref{app:reporting-audit} gives all 210 ratings.

\paragraph{Paired comparisons.}
We selected three studies for within-study comparisons using the
criteria in Appendix~\ref{app-date}. Two evaluate transfers
in both directions for each pair of models \citep{SEAGym,MoHA}.
For each direction, we compare the transferred harness with the
initial harness and with one developed for the receiving model
(Table~\ref{tab:directions}). The third study compares searches
starting from the transferred harness and the initial configuration
under the same limits on rounds and proposals
\citep{SelfImprovementMemory}. We compare the final scores for each
target setting (Table~\ref{tab:matched-search}). The paired analyses count
transfer directions and search settings within these studies.
The 35 studies in Figure~\ref{fig:corpus-flow} alone determine
the audit and matrix counts.

\paragraph{Use of AI tools.}
We used OpenAI Codex to help identify and screen studies for the paired
comparisons, transcribe scores, check and correct extracted values and
ratings against the original papers, and implement the analyses.
Antigravity and OpenAI Codex also assisted with drafting, editing and
typesetting the manuscript.

\section{A Taxonomy of Harness Transfer}\label{sec:taxonomy}

A workflow that performs well on two models may have been deployed
unchanged on both, or selected independently for each model. Only
the first design tests whether the workflow itself transfers.
The second tests whether a search procedure can find a useful
workflow for each model \citep{ADAS,AFlow}.

\begin{figure}[htbp]
\centering
\BeginAccSupp{method=escape,Alt={Taxonomy diagram organizing harness transfer claims along three coordinates: What Transfers (granularities L0 through L6 and generator G), Across What Shift (axes A1 through A6 plus infrastructure overlays calibrated against A0), and Target Adaptation Regime (frozen, lightweight, re-optimization, regeneration, co-adaptation), annotated with predictors P1-P5 and failure anti-patterns AP1-AP7.}}%
\includegraphics[width=\linewidth]{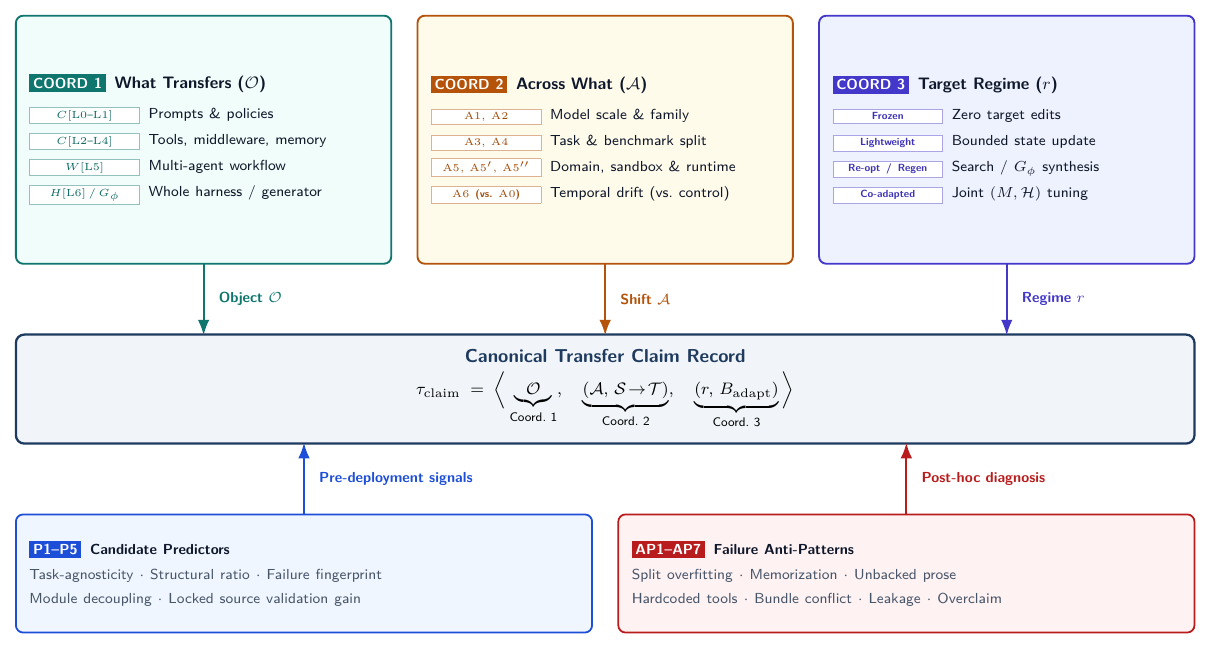}\EndAccSupp{}
\caption{\textbf{Classifying a transfer comparison.} The three
dimensions describe what was reused, where it was deployed, and what
could change before testing. Failure modes (Section~\ref{sec:failure-modes})
and candidate predictors (Section~\ref{sec:predictors}) provide additional
diagnostic information.}
\label{fig:taxonomy}
\end{figure}

We describe each comparison by the object reused $\mathcal{O}$, the
set of deployment conditions that change $\mathcal{A}$, and the
adaptation regime $r$ (Figure~\ref{fig:taxonomy}). A paper may support
several comparisons. An experiment that changes both the model and
the runtime, for instance, estimates their joint effect. Counting
it as two separate tests would overstate the evidence for each.

\subsection{Transfer Objects}
\label{sec:what-transfers}

A functional responsibility can span several implementations.
Verification, for example, may be a test wrapper in a single loop or
a separate agent in a workflow. Following the distinction between
the object and the setting in transfer learning \citep{PanYangTransferLearning},
we identify the smallest artifact or procedure whose use at the target
the experiment isolates. The implementation, persistent state and
interface to the host define the boundary of that artifact
(Table~\ref{tab:etclovg-crosswalk}).

\subsubsection{Components}
\label{sec:component-transfer}

A component comparison varies one part of a fixed host harness against
the implementation it replaces \citep{Yosinski2014}. Local instructions
($\mathrm{L0}$) and system prompts ($\mathrm{L1}$) shape how the model
interprets a task \citep{ReAct,Lester2021,PromptTuningTransfer}.
Tool schemas ($\mathrm{L2}$) specify the actions it can request and
the results it receives
\citep{SchickToolformer2023,PatilGorilla2024,CodeAct,ZhangAutoCodeRover2024}.
Middleware ($\mathrm{L3}$) implements parsing, retries, and validation,
including finite-state control \citep{BouzeniaRepairAgent2025}.
A request to verify a patch and a runtime check that blocks submission
until tests pass therefore belong to different levels.

Context, memory, and skills ($\mathrm{L4}$) include both the stored
material and the routines that retrieve it
\citep{PackerMemGPT2023,Voyager,AgentWorkflowMemory}. A fixed store can
produce different outcomes when models use long contexts differently
\citep{LiuLostMiddle2024}. Rebuilding the store from target interactions
changes the artifact as well \citep{ChenSkVM2026}. We record coupled
edits together, for example $C[\mathrm{L2}{+}\mathrm{L3}]$ when a
schema and its parser change in the same comparison.

\subsubsection{Workflows and complete harnesses}
\label{sec:workflow-transfer}\label{sec:whole-harness-transfer}

A workflow $W[\mathrm{L5}]$ specifies how component outputs reach
subsequent steps, when the controller branches, and when execution
ends. Examples include agent graphs, operator schedules, and hierarchical
controllers \citep{ADAS,AFlow,zhang2025maas,HoH}. A workflow can remain
fixed while a different model carries out each step. Reusing a workflow
therefore requires identifying the graph and routing rules across settings.

A complete harness $H[\mathrm{L6}]$ also includes its runtime configuration,
tools, and persistent assets \citep{AHE,MetaHarness,JITAgent,HarnessDev,HELIX}.
A comparison at this level is directly relevant to a team considering
whether to deploy the package. Deciding whether to retain a particular
tool requires a narrower comparison on the target.

\subsubsection{Generators and search procedures}
\label{sec:method-transfer}

A generator $G_\phi$ maps a target specification $x_t$ to a harness
$\mathcal{H}_t=G_\phi(x_t)$. Its reusable elements can include learned
parameters, search operators, and selection rules. Examples range from
just-in-time synthesis and evolutionary search
\citep{JITAgent,MetaHarness,SinhaDGM2025} to editors trained through
reinforcement learning \citep{HarnessR1,LEGORL,SWEGym}. The distinction
is observable in workflow search. The operator library and the scoring
rule belong to the generator. The particular graph evaluated with a
new executor is its output \citep{ADAS,AFlow}.

\subsection{Changes in Deployment Conditions}
\label{sec:across-what}

What counts as a change of setting depends on the claim. Moving to a
new benchmark can leave the executor and the task objective unchanged.
Conversely, an update to the runtime can change execution even on the
same benchmark. We therefore expand Eq.~\eqref{eq:source-target} to
record benchmark provenance $B$, domain and action modality $D$, runtime
$\rho$, and version or time $\tau$.
\begin{equation}
\label{eq:axis-set}
\widetilde{\sourcecfg}=(M_s,T_s,B_s,D_s,E_s,\rho_s,\tau_s),\qquad
\widetilde{\targetcfg}=(M_t,T_t,B_t,D_t,E_t,\rho_t,\tau_t).
\end{equation}
The set $\mathcal{A}$ contains the axes along which the configurations
differ. Table~\ref{tab:transfer-axes} distinguishes six principal axes
and two infrastructure changes. A comparison within the source setting
serves as a control ($\mathrm{A0}$).

\begin{table}[htbp]
\centering
\caption{\textbf{Operational definitions of transfer axes and overlays.}
$\mathrm{A0}$ serves as the in-distribution source control; $\mathrm{A1}$--$\mathrm{A6}$
capture principal configuration shifts; and $\mathrm{A5}',\mathrm{A5}''$ capture
execution-infrastructure shifts.}
\label{tab:transfer-axes}
{\scriptsize
\setlength{\tabcolsep}{4pt}
\begin{tabular}{@{}L{0.07\linewidth}L{0.21\linewidth}L{0.31\linewidth}L{0.34\linewidth}@{}}
\toprule
\textbf{Code} & \textbf{Source $\to$ target shift} & \textbf{Preferred hold-fixed control} & \textbf{Core question} \\
\midrule
\textbf{A0} & No configuration shift & Identical $M,T,B,D,E,\rho,\tau$ & What is the source-side gain $\gain_s$ or baseline sensitivity? \\
\textbf{A1} & Within-family model scale & Fixed $T,B,D,E,\rho,\tau$ & Does the harness scale across checkpoints sharing tokenizer and alignment? \\
\textbf{A2} & Cross-family or capability ($\mathrm{A2}^*$: strong$\to$weak) & Fixed $T,B,D,E,\rho$; explicit direction $M_s\!\to\!M_t$ & Does advantage survive tokenizer, alignment, and tool-calling differences? \\
\textbf{A3} & Task objective or family & Fixed $M,D,E,\rho$ and grading protocol & Does the harness capture reusable procedural logic beyond source task cues? \\
\textbf{A4} & Benchmark split or provenance & Nominal task/domain fixed; disjoint target split & Does the gain survive distribution or provenance shift across benchmarks? \\
\textbf{A5} & Domain or action modality & Fixed $M$ where feasible; explicit action shift & Does the harness transfer across distinct modalities and success semantics? \\
\textbf{A5$'$} & Sandbox, OS, or tool backend & Fixed $M,T,B$ and harness control logic & Does the harness survive altered container, OS, or API execution surfaces? \\
\textbf{A5$''$} & Host runtime, SDK, or substrate & Fixed $M,T,B,E$; re-hosted substrate & Does re-hosting preserve operational semantics and task advantage? \\
\textbf{A6} & Model, API, or domain release & Fixed nominal task/domain; forward-chaining & Does the advantage persist across checkpoint updates and version drift? \\
\bottomrule
\end{tabular}}
\end{table}

\subsubsection{Model family and capability}
\label{sec:axis-model}\label{sec:axis-family}

Within a model family ($\mathrm{A1}$), differences in parameter count or
context capacity may change how much support the harness provides.
Comparisons between Llama-2-13B and Llama-2-70B illustrate this setting
\citep{BattleGollapudi2024,MetaHarness}. Across families ($\mathrm{A2}$),
tokenization, instruction tuning, and tool invocation conventions may
also vary \citep{HarnessBench}. The direction of transfer matters because
a routine useful to one model may duplicate capabilities of another.

We use $\mathrm{A2}^*$ when a stronger model builds a harness for
a weaker executor. This relation can occur within a model family. Related work on weak-to-strong supervision studies
the transfer of information through model training
\citep{BurnsWeakToStrong2023}. For harness generation, the relevant
distinction is between the model that builds the harness $M_b$, the
executor used during selection $M_s$, and the executor evaluated at
the target $M_t$ \citep{AI4AI}. Identifying these roles distinguishes
a change of executor from a change in the procedure used to construct
the harness.

\subsubsection{Task objective and benchmark provenance}
\label{sec:axis-task}\label{sec:axis-benchmark}

A change of task ($\mathrm{A3}$) tests whether a routine or tool function
supports a different objective in a shared environment
\citep{TaylorStone2009,AgentWorkflowMemory,BreakItDown,zhang2024agentoptimizer}.
A change of benchmark ($\mathrm{A4}$) varies the provenance of the
evaluation tasks within a broader domain, as in the transfer from
Terminal-Bench to SWE-bench Verified \citep{AHE}. A partition constructed
to induce a distribution shift can serve the same purpose
\citep{Koh2021WILDS}. Holding out a sample from the original population
instead tests generalization within that setting ($\mathrm{A0}$).
Both designs require separation of selection and evaluation
\citep{RethinkingHE,MultiHarnessRL}.

\subsubsection{Action modality, environment, and runtime}
\label{sec:axis-domain}\label{sec:axis-environment}\label{sec:axis-runtime}

Moving from repository repair to desktop interaction \citep{OSWorld},
embodied exploration \citep{Voyager}, or scientific discovery
\citep{HarnessDev} changes what the agent can observe and what its
actions accomplish ($\mathrm{A5}$). Changes in infrastructure can also
affect execution while leaving the task objective intact. An environment
change ($\mathrm{A5}'$) replaces the sandbox, operating system, command-line
tools, or service backend \citep{HarnessBench}. A runtime change
($\mathrm{A5}''$) moves the harness to a different execution framework,
virtual machine, or SDK \citep{ISO25010,ChenSkVM2026}. In the latter case,
successful execution establishes portability. Evaluating transfer further
requires checking how scheduling, state, permissions, and termination
affect performance relative to the baseline.

\subsubsection{Temporal and composite shifts}
\label{sec:axis-time}

Successive releases of models, APIs, and toolchains can change the
conditions under which the same harness operates. Temporal comparisons
($\mathrm{A6}$) follow these changes in release order and may also track
drift in the task population
\citep{Gama2014,wu2024streambench,ChenZahariaZou2024,HarnessDrift,KeEvoHarnessBench2026}.
Where several conditions change together, we retain the complete set
$\mathcal{A}$ \citep{HarnessDev,AI4AI}. A comparison within the original
configuration ($\widetilde{\targetcfg}=\widetilde{\sourcecfg}$) can supply
the source gain $\gain_s$ for estimating retention. We record it as
$\mathrm{A0}$ and exclude it from counts of target comparisons.

\subsection{Target Adaptation Regimes}
\label{sec:adaptation-regimes}
\label{sec:adaptation-regime}

Two teams can start from the same harness and deploy it on the same
model yet conduct different experiments. One may translate an API call
using the interface specification. The other may also inspect failed
target runs and revise the retry policy. The first change enables
execution. The second uses evidence from the target to improve behavior.
We distinguish five regimes according to which changes are permitted
and record their costs separately.

\paragraph{Frozen reuse.}
\label{sec:regime-frozen}
The source artifact remains fixed apart from compatibility changes
made without performance feedback (Section~\ref{sec:compatibility-porting}).
An agent can still accumulate state within an episode. In the workflow
studies of ADAS and AFlow, the selected graph can be evaluated on a
different executor without running the search again \citep{ADAS,AFlow}.
Other examples include transferring learned functions between mathematics
topics and deploying previously induced web routines
\citep{zhang2024agentoptimizer,AgentWorkflowMemory}.

\paragraph{Lightweight adaptation.}
\label{sec:regime-lightweight}
The developer fixes the control structure and tool interfaces but
allows a specified part of the state or configuration to change.
A web agent that saves newly induced routines across episodes can
benefit from earlier target tasks \citep{AgentWorkflowMemory}.
Feedback buffers and role-specific graph memories provide related
mechanisms \citep{wu2024streambench,zhang2025gmemory}. Interpreting
the gain requires knowing which observations entered memory and when.

\paragraph{Re-optimization.}
\label{sec:regime-reoptimization}\label{sec:regime-reopt}
Search begins from the source artifact and can revise its prompts,
control flow, or module composition in response to target feedback.
Techniques for exploring these choices include module search
\citep{AgentSquare}, joint prompt and topology optimization
\citep{MASSGoogle2025}, and trajectory recombination
\citep{guo2025seagent}. To assess the value of this starting point,
one can run the same search from a generic initial configuration.

\paragraph{Regeneration.}
\label{sec:regime-regeneration}\label{sec:regime-regen}
The source supplies a generator. A target-specific workflow may then
be synthesized for each task, as in MAS-GPT and MaAS
\citep{MASGPT,zhang2025maas}. Synthesis and validation consume resources
even if developers leave the generator unchanged. Their cost depends
on how often the generated software can be reused.

\paragraph{Model--harness co-adaptation.}
\label{sec:regime-coadaptation}\label{sec:regime-co-adaptation}
Editing the harness changes the trajectories available for model
training. Updating the model can in turn change which tools and
instructions are useful \citep{HELIX,chen2026depo,HarnessDrift}.
A comparison of joint updates with the initial system captures their
combined effect. Separate model-only and harness-only updates are needed
to estimate how the two interventions interact.

\subsection{From Classification to Evidence}
\label{sec:transferability-space}

Consider two reports that both evaluate workflows on multiple models.
AFlow can take a graph selected using one model and execute it with
another \citep{AFlow}. AgentSquare can search the same module space
separately for each model \citep{AgentSquare}. Both studies demonstrate that developers can use a search procedure
in more than one setting. The AFlow comparison additionally estimates
the effect of deploying a previously selected graph.

Appendix~\ref{app:examples} illustrates this distinction using sixteen
conference papers. The examples include directed transfers, independent searches,
and studies of particular mechanisms. ADAS and AFlow are the two
papers shared with the screened corpus. Each observation in the
transfer matrix comes from a record in Appendix~\ref{app:matrix}.
The examples illustrate how to classify a comparison without
adding observations to the matrix.

\section{What Transfers and Under Which Conditions?}
\label{sec:empirical}

The AHE example in Section~\ref{sec:introduction} raises a question of
attribution. If a tool improves performance during development, what
can we infer about its contribution on a new model tested only with
the complete harness? We start by identifying which artifacts the
studies evaluated separately at the target.

\subsection{Coverage of the Evidence}
\label{sec:distribution-of-evidence}\label{sec:matrix-methodology}

Of the 46 records in Appendix~\ref{app:matrix}, 19 describe performance
at the source and five examine changes in policy, scaffold, or builder
platform. The remaining 22 compare interventions at a target. They come
from 17 studies, some of which evaluate several models or tasks
(Table~\ref{tab:evidence-distribution}). We count each study once per
cell when assessing replication.

\begin{table}[htbp]
\centering
\caption{\textbf{Studies and experimental records in the reporting audit.}
Task groups partition the records in Appendix~\ref{app:matrix}.
A study can contribute records to several groups. Publication periods
refer to the year of first public release.}
\label{tab:evidence-distribution}
{\footnotesize
\setlength{\tabcolsep}{4pt}
\begin{tabular}{@{}L{0.21\linewidth}L{0.41\linewidth}rr@{}}
\toprule
\textbf{Stratum} & \textbf{Scope} & \textbf{Studies} & \textbf{Observations} \\
\midrule
\textbf{Corpus totals} & Screened inclusions (Tier~1 + Tier~2) & 35 & 210 audit ratings \\
\quad Tier~1 (coded) & Target comparisons, controls and diagnostics & 21 & 46 records \\
\quad Tier~2 (adjacent) & Optimization / partial disclosure (audit \& mechanisms) & 14 & --- \\
\midrule
\textbf{Tier~1 tasks} & Coding and terminal tasks only & 10 & 24 records \\
 & Coding and other tasks in one panel & 2 & 2 records \\
 & Other tasks only & 11 & 20 records \\
\midrule
\textbf{First release} & 2023--2024 & 6 (5 T1, 1 T2) & 5 records \\
 & 2025--2026 & 29 (16 T1, 13 T2) & 41 records \\
\bottomrule
\end{tabular}}
\end{table}

\begin{figure}[htbp]
\centering
\BeginAccSupp{method=escape,Alt={Heatmap matrix of empirical transferability across object granularities (L0 through L6 and generator G) as rows and transfer axes (A0 source control, A1 through A6, and infrastructure overlays) as columns, summarizing replicated, provisional, attenuated/mixed, non-pp/panel, and unpopulated cells across 21 Tier-1 studies and 46 coded records.}}%
\includegraphics[width=\linewidth]{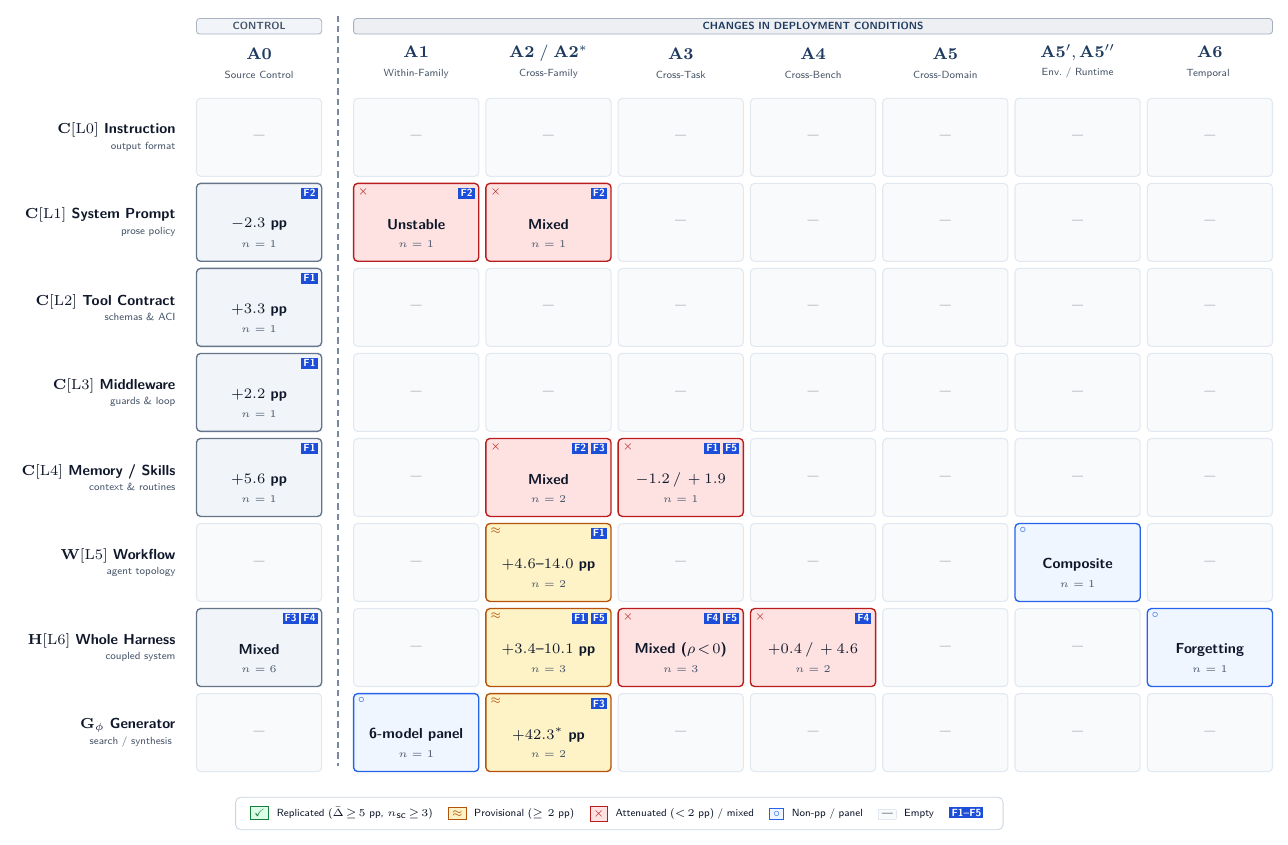}\EndAccSupp{}
\caption{\textbf{Evidence by artifact and deployment change.}
The shaded left column lists source controls without rating transfer.
The seven target columns summarize
22 comparisons from 17 studies. Counts refer to distinct studies, some
of which report panels or outcomes other than percentage points.
Mixed results include gains and losses within a study. The starred
generator result is the best of 57 runs against an unscaffolded model.
A dash indicates an unobserved cell (Appendix~\ref{app-b-aggregation}).}
\label{fig:matrix}
\end{figure}

Coding and terminal tasks account for 24 records. Two more combine
coding with other tasks \citep{HarnessX,HarnessDev}. Even in this
well-represented setting, component effects are difficult to trace.
In Figure~\ref{fig:matrix}, the tool and middleware rows contain
ablations only at the source. The cross-family results for the same
system appear in the row for complete harnesses.

The matrix groups eight kinds of artifact by seven categories of change.
It combines the environment and runtime columns and shows strong-to-weak
generation alongside other cross-family results. Each record retains its
adaptation regime where reported. We discuss those regimes separately in
Section~\ref{sec:how-much-adaptation}. A study can inform several cells,
and a comparison spanning several changes cannot identify their separate
effects.

Of the 56 target cells, 12 contain observations. We use 2 percentage
points (pp) as a descriptive threshold for improvement, a scale comparable
to some component ablations and sensitive to run-to-run variation
\citep{AHE,MultiHarnessRL}. Our replication criterion requires a mean
gain of at least 5~pp, at least three studies reporting comparable
numerical gains, and no contradictory results
(Appendix~\ref{app-b-aggregation}). No target cell contains more than
two such studies. Varying the gain threshold from 3 to 7~pp therefore
leaves the conclusion unchanged at the three-study requirement.
An empty cell means that the extracted records contain no comparison
of that kind. It gives no estimate of the likely effect.

\subsection{What the Target Comparison Isolates}
\label{sec:which-artefacts}

\subsubsection{Complete harnesses across model families}
\label{sec:middleware-advantage}

\begin{findingbox}{F1. Complete harnesses can retain an advantage across models}
Two coding studies report gains of $3.4$ to $10.1$~pp over their respective seed
harnesses after switching model families. Both moved the complete harness
unchanged. Neither comparison isolates the contribution of its middleware.
\end{findingbox}

AHE evaluated the harness developed with GPT-5.4-high on three additional
model families using Terminal-Bench~2 \citep{AHE}. Relative to the initial
harness, success increased from $51.7\%$ to $61.8\%$ on DeepSeek-V4-Flash,
from $56.2\%$ to $62.5\%$ on Qwen3.6-Plus, and from $36.5\%$ to $41.6\%$ on
Gemini-3.1-Flash-Lite-Preview. HarnessCompass followed a similar design on
SWE-bench Verified. The harness developed with GPT-5.4 increased Pass@1
on Claude Sonnet~4.6 from $70.2\%$ to $73.6\%$ across 450 held-out
instances \citep{HarnessCompass}. In each comparison, the benchmark
remained fixed as the executor changed.

AHE tested the new executors on the same 89 Terminal-Bench~2 tasks
used for development \citep[Figure~3]{AHE}. HarnessCompass reserved
450 tasks for testing. Its result therefore provides evidence that
the advantage can persist when both the model and the tasks change.

Even on the source model, the gains from separate interventions do
not add up to the gain from the package. In AHE, the three favorable
ablations for tools, middleware, and memory sum to $11.1$~pp. The
prompt alone reduced success by $2.3$~pp, and the complete harness
gained $7.3$~pp \citep[Table~3]{AHE}. Several components can act on
the same failure. Their separate effects therefore give little basis
for predicting how much the package would lose if a particular
component were removed on a new model.

\subsubsection{Direction of transfer and choice of baseline}
\label{sec:direction}

A successful transfer from one model to another gives little guidance
about the reverse move. Consider a harness developed for the
Qwen3.5-27B planner in MoHA \citep[Table~2a]{MoHA}. On Video-MME-v1
Long, it raised accuracy with GPT-5.5 from $66.2\%$ to $71.6\%$.
In the reverse direction, the GPT-5.5 harness lowered accuracy with
Qwen3.5-27B from $53.9\%$ to $50.4\%$. The observer and specialist
models remained fixed. Each comparison used the initial harness
on the receiving planner as its baseline.

\begin{table}[htbp]
\centering
\caption{\textbf{How often does a transferred harness outperform the alternative?}
Each triple counts wins, ties, and losses against the indicated baseline.
A reversal occurs when the gains over the initial harness have strictly
opposite signs in the two directions of a model pair. Counts are based
on the point estimates in MoHA \citep[Table~2]{MoHA} and
SEAGym \citep[Table~28]{SEAGym}.}
\label{tab:directions}
{\footnotesize
\setlength{\tabcolsep}{5pt}
\begin{tabular}{@{}llrccc@{}}
\toprule
Study & Setting & Directions & Initial & Target-specific & Reversals \\
\midrule
MoHA & Planner & 6 & 5/0/1 & 0/0/6 & 1/3 \\
MoHA & Observer & 2 & 2/0/0 & 0/0/2 & 0/1 \\
SEAGym & In distribution & 6 & 2/1/3 & 1/0/5 & 0/3 \\
SEAGym & Out of distribution & 6 & 1/1/4 & 1/0/5 & 1/3 \\
 
\bottomrule
\end{tabular}}
\end{table}

The choice of baseline changes the interpretation even when the
direction is fixed. Five of the six planner transfers improved on the
initial harness (Table~\ref{tab:directions}). Four gained at least
$3$~pp, three at least $5$~pp, and two at least $7$~pp. All six fell
short of the target-specific harness by at least $5$~pp. Replacing the
observer with the planner fixed gave the same ordering in both
directions. The target-specific harness requires development effort
that immediate reuse avoids. The score difference measures the
accuracy at stake in that choice.

SEAGym evaluates DeepSeek-V4-Flash, GLM-5.1, and GPT-5.4 on
55 held-out tasks from the training domains and 80 tasks from
other domains \citep[Table~28]{SEAGym}.
On the first set, each model benefited from its own harness. Of the
six transfers between models, two improved on the initial harness,
one tied, and three lost ground. The harness developed with DeepSeek
raised success by $7.3$~pp on GLM but reduced it by $3.6$~pp on
GPT-5.4. On the second set, GPT-5.4 lost $7.5$~pp with its own
harness and $5.0$~pp with the GLM harness. A comparison with the
target-specific harness alone would thus suggest a $2.5$~pp advantage
for reuse while obscuring the loss relative to the initial harness.

\subsubsection{Selecting workflows and routines}
\label{sec:workflow-selection}
Two workflow studies illustrate how the reported advantage depends
on what was selected before the move and what it replaces afterwards.
On ARC, ADAS transferred three agents discovered with GPT-3.5 to GPT-4
\citep[Table~3]{ADAS}. The best of the three on GPT-4 scored $37.0\%$,
compared with $23.0\%$ for the strongest manually designed agents.
The agent that ranked first on GPT-3.5 scored $30.0\%$ on GPT-4.
Thus the $14.0$~pp margin in Figure~\ref{fig:matrix} describes the
best result in the target panel. Choosing the source leader would
have yielded a $7.0$~pp margin over the same comparator.

AFlow shows the complementary effect of changing the comparator while
keeping the transferred workflow fixed. On HumanEval, a workflow
selected with GPT-4o-mini scored $95.4\%$ with Claude~3.5 Sonnet
\citep[Table~2]{AFlow}. Direct generation scored $90.8\%$, giving the
$4.6$~pp advantage recorded in the matrix. Chain-of-thought prompting
with self-consistency scored $93.9\%$, reducing the margin to $1.5$~pp.
The two margins fall on opposite sides of our descriptive $2$~pp
threshold. The choice between direct generation and a stronger
alternative therefore matters even before accounting for inference cost.

\paragraph{Granularity of reuse.}
A developer can also keep a library fixed while allowing the agent to
choose a different routine for each task. ModularRSI permits this form
of selection on Terminal-Bench~2.0. Mean success across rollouts rose
from $59.55\%$ to $61.80\%$ with GLM-5.2 and from $41.57\%$ to $44.94\%$
with MiniMax-2.5 \citep[Table~2]{ModularRSI}. These results include the
agent's choice of routine. Holding retrieval fixed instead makes the
contents of two libraries directly comparable. With category-based
routing, substituting a library taught to a different model reduced
DeepSeek-V4-Flash's acceptance rate from $93.3\%$ to $83.3\%$
\citep[Tables~5--6]{TeachingHarness}.

The scope of a routine matters as well. Across eleven models,
Break-It-Down reports a loss of $1.2$~pp
when replaying whole-task skills and a gain of $1.9$~pp when reusing
subroutines \citep{BreakItDown}. Because the two baselines differ
($22.1\%$ and $24.8\%$, respectively), a direct estimate of the effect
of decomposition would require repeating both comparisons against a
common baseline.

\subsubsection{Prompt selection across models}
\label{sec:prose-curse}

\begin{findingbox}{F2. Prompt rankings depend on the model}
A prompt selected for one model can lose its advantage on another.
The available comparisons concern system prompts ($\mathrm{L1}$).
No Tier-1 study in the matrix isolates an instruction primitive
($\mathrm{L0}$) at the target.
\end{findingbox}

On GSM8K, PE2 compared prompts optimized for text-davinci-003 or
PaLM~2-L with a zero-shot chain-of-thought prompt. The optimized prompts
generally performed better on Mistral-7B and Yi-6B. On GPT-3.5-Turbo-Instruct,
the baseline outperformed every optimized prompt
\citep[Appendix~A.3]{PE2PromptEngineer2023}. The ranking of 60 system
messages likewise varied across Mistral-7B, Llama-2-13B, and Llama-2-70B
\citep{BattleGollapudi2024}.

A prompt need not rank first to improve on a model's default behavior.
In Code-to-Harness, an agent distilled a numerical search procedure
into 197 words of instructions. The same text reduced mean regret on
quadratic problems for both Gemini Flash and Claude Sonnet. After
20 evaluations per problem, mean regret fell from $69.5$ to $36.0$
for Flash and from $83.5$ to $47.3$ for Sonnet
\citep[Table~2a]{CodeToHarness}. In both cases the instructions helped
the model find solutions closer to the optimum.

When developers edit the prompt for the receiving model, the gain
can also reflect those edits. In PromptAgent, prompts selected with GPT-3.5
outperformed the baselines on 11 of 12 tasks with GPT-4 and seven
with PaLM~2 \citep[Section~4.2 and Table~3]{PromptAgent2023}. Some
PaLM~2 prompts were edited to elicit the required output format.
The aggregate therefore includes the effect of adaptation. We use
this result as qualitative evidence outside the frozen comparisons
in Figure~\ref{fig:matrix}.

Reusing a retriever lets the demonstrations change with each task
while the selection procedure stays fixed. On BLOOM-7.1B, UPRISE
improved the mean score over zero-shot prompting in five of seven
task clusters, tied in one and lost ground in one
\citep[Table~1]{UPRISE2023}. Reading comprehension rose from $32.3$
to $33.5$, whereas coreference resolution fell from $69.4$ to $67.0$.
These opposing effects account for the mixed rating for retrieval
in Figure~\ref{fig:matrix}. Isolating the role of representation
would require implementing the same selection rule in prose and code
\citep{PanNLAH2026} with the tools and feedback held fixed.

\subsection{Variation Across Models and Benchmarks}
\label{sec:across-settings}

When two models gain different amounts from a harness, their initial
scores matter. A model that already solves most tasks has less room
to improve, even if it makes effective use of the intervention.

\subsubsection{Baseline performance and room for improvement}
\label{sec:inverse-scaling}

\begin{findingbox}{F3. Larger gains on some smaller models}
A frozen retrieval program gave larger absolute gains to the smaller
model in each of two families. Differences in baseline accuracy make it
difficult to attribute this pattern to model size.
\end{findingbox}

On 200 unseen mathematics problems, Meta-Harness compared a retrieval
program selected with GPT-OSS-20B against solving the problems without
retrieval \citep[Table~6]{MetaHarness}. The program improved Pass@1 by
$8.7$~pp on GPT-5.4-nano and $1.6$~pp on GPT-5.4-mini. The corresponding
gains on Gemini-3.1-Flash-Lite and Gemini-3-Flash were $6.3$ and
$3.7$~pp. The published mean of $4.7$~pp includes GPT-OSS-20B, so we
use the four other models to assess cross-family transfer.

A lower starting score gives a model more room to improve, but
the model may use little of that room. On Terminal-Bench~2.1,
a harness developed with Gemini~3.5 Flash raised success from
$64.6\%$ to $78.7\%$ ($+14.1$~pp). Deployed unchanged with Gemini~3.1
Flash Lite, it raised success from $11.2\%$ to $14.6\%$ ($+3.4$~pp)
\citep[Table~4]{RRSI}. The model with the lower baseline gained less.
Normalizing by the remaining headroom (Eq.~\eqref{eq:headroom-normalised})
accounts for the ceiling on the gain. It leaves open how well a
particular routine suits each model.

A planning routine, for example, may constrain a model that already
follows a similar procedure. The sensitivity of prompt rankings to
the executor \citep{BattleGollapudi2024} suggests a test. For models
with similar baseline accuracy, the ceiling on improvement is also
similar. A difference in gains that disappears when the routine is
removed would implicate the routine itself.

When a builder generates a new scaffold for each target, the gain
also depends on which run the evaluator selects. In AI4AI, GPT-5.4-mini
averaged $48.8\%$ without a scaffold across four theory-of-mind
benchmarks. Across 57 automated builds, mean accuracy was $76.3\%$
($+27.5$~pp). The best build, produced by GPT-5.5, reached $91.2\%$
(reported gain $+42.3$~pp), below the $93.9\%$ achieved with the
human-designed UserHarness \citep[Table~1]{AI4AI}. HarnessX likewise
optimized separately for each model on ALFWorld, with gains ranging
from $11.2$~pp on Claude Sonnet~4.6 to $44.0$~pp on Qwen3.5-9B
\citep{HarnessX}. Both experiments measure what developers can achieve
by tailoring the software to the target.

\subsubsection{Benchmark changes and held-out evaluation}
\label{sec:benchmark-gap}

\begin{findingbox}{F4. Source gains can shrink on new tasks}
The advantage of one frozen harness fell from $7.3$~pp on its original
benchmark to $0.4$~pp on another. A separate study found little benefit
on held-out tasks within one benchmark. These tests answer different questions.
\end{findingbox}

With the model and harness fixed, AHE's advantage over the seed
fell from $7.3$~pp on Terminal-Bench~2 to $0.4$~pp on SWE-bench
Verified ($75.2\%\to75.6\%$). On SWE-bench Verified the evolved
harness used about $12\%$ fewer tokens \citep{AHE}. A developer
concerned with inference cost may therefore have reason to keep
the harness even where its success rate changes little.

Comparing gains across benchmarks ($\mathrm{A4}$) requires a common
unit of success. HELIX transferred a portfolio from LiveCodeBench
repair to SWE-bench. It resolved 86 of 110 attempts against 81 for
its baseline ($+4.55$~pp), with two attempts on each of 55 instances
\citep{HELIX}. A second successful attempt on an already solved
instance raises success per attempt while leaving the number of
solved tasks unchanged. We therefore keep this estimate separate
from AHE's task-level gain.

The sign of a gain can change even with the target benchmark fixed.
TransHarness varied the number of source tasks, collecting three
trajectories per task, and evaluated each harness on the same 113
DeepSWE v1.1 tasks \citep[Table~3]{TransHarness}. Relative to Mini-SWE,
harnesses developed on 25 and 50 tasks lost $3.2$ and $2.4$~pp,
respectively. Those developed on 75 and 100 tasks gained $1.2$ and
$3.2$~pp. A loss on a new benchmark can thus reflect the amount of
source experience as well as the change in tasks.

One way to separate these explanations is to test the selected harness
on fresh tasks from its development benchmark first ($\mathrm{A0}$).
For each of two models, \citet{RethinkingHE} used 45 Terminal-Bench~2.1
tasks for search, ten for selection, and 34 for testing. Test gains
over the initial harness were $1.2$~pp for Claude Opus~4.6 and zero
for GPT-5.4. The mean of $0.6$~pp shows how little improvement
reached unseen tasks even when both model and benchmark stayed fixed.

Small average gains also raise questions about uncertainty and
consistency across tasks. Across 24,000 sealed rollouts, cross-harness
credit assignment improved on within-harness assignment by an
estimated $0.25$~pp, with a $95\%$ confidence interval spanning zero
($[-0.48,+1.02]$~pp, \citealp{MultiHarnessRL}). Across 30 harnesses
and 12 model--problem pairs, \citet{GuptaNoSuperiorHarness2026} found
no universal winner after correcting for multiple comparisons.
Breaking down an average by task can reveal where a harness helps
and where it causes regressions.

\subsubsection{Variation across repositories and tasks}
\label{sec:model-agnostic-failures}

\begin{findingbox}{F5. Average gains can conceal local losses}
On SWE-bench Verified, the harness transferred to Claude Sonnet~4.6
raised overall Pass@1 by $3.8$~pp but lowered it by $4.5$~pp on
\texttt{sphinx} and $10.5$~pp on \texttt{pytest}.
\end{findingbox}

The repository breakdown covers all 500 tasks, including the 50 used
to develop the harness on GPT-5.4. On this set, Pass@1 rose from
$70.0\%$ to $73.8\%$. The held-out gain in F1 was $3.4$~pp on the
other 450 tasks \citep[Tables~3--4]{HarnessCompass}.

Each repository recorded four fewer successful attempts.
With two attempts per task, the success rate fell from $58/88$ to
$54/88$ on the 44 \texttt{sphinx} tasks and from $32/38$ to $28/38$
on the 19 \texttt{pytest} tasks. The smaller denominator accounts for
the larger drop on \texttt{pytest}. The aggregate rates do not reveal
how many distinct tasks regressed.

A similar reversal occurs across programming languages. With the
executor fixed, the JavaScript harness in \citet[Figure~7]{YangOneRecipe2026}
exceeded the gain from native development on C++ but fell below the
initial harness on TypeScript. Of the 20 directed language pairs, 18
yielded a positive gain over the initial harness. The TypeScript loss
would be easy to miss in that count. Break-It-Down likewise reports
losses for particular combinations of model and benchmark after skill
replay \citep{BreakItDown}, and HarnessDev observes regressions on
held-out tasks after optimization \citep{HarnessDev}.

Execution traces can help locate the source of a regression.
On 50 Terminal-Bench Pro tasks, \citet{ScaffoldEffect} observed similar
failure profiles for each harness across two models. Reasoning errors
predominated for Goose, verification failures and exhausted turn budgets
for OpenHands-SDK, and timeouts or stalled processes for OpenCode.
Even a training signal can reveal which harness produced a rollout.
In Multi-Harness RL, a classifier given only the advantage computed
across harnesses identified the generating harness $4.48$~pp more
accurately than under shuffled labels \citep[Table~9]{MultiHarnessRL}.
Attributing a repository loss to a particular behavior would require
comparing traces on the affected tasks before and after transfer.

\subsection{How Adaptation Changes the Interpretation of a Gain}
\label{sec:how-much-adaptation}

A performance difference between two adaptation regimes can arise
because they operate on different kinds of artifacts. In the 22 target
comparisons, all three instances of regeneration concern generators,
whereas all three workflow comparisons evaluate frozen workflows
(Table~\ref{tab:adaptation-by-object}). Comparing their scores would
change both the artifact and the opportunity to adapt.

\begin{table}[htbp]
\centering
\caption{\textbf{Adaptation in the 22 target comparisons.}
Each record contributes once. The mixed skill and harness transplant
in row~41 of Appendix~\ref{app:matrix} counts as a complete harness.
Rows~32--34 lack a regime label. The adapted record tracks continual
updates without assigning them to a particular search regime.}
\label{tab:adaptation-by-object}
{\small
\setlength{\tabcolsep}{5pt}
\begin{tabular}{@{}lrrrrr@{}}
\toprule
Artifact & Frozen & Regenerated & Adapted & Unspecified & Total \\
\midrule
Component & 4 & 0 & 0 & 3 & 7 \\
Workflow & 3 & 0 & 0 & 0 & 3 \\
Complete harness & 8 & 0 & 1 & 0 & 9 \\
Generator & 0 & 3 & 0 & 0 & 3 \\
\midrule
Total & 15 & 3 & 1 & 3 & 22 \\
 
\bottomrule
\end{tabular}}
\end{table}

The 15 frozen comparisons assess what can be carried forward without
target tuning. In the package and workflow studies, for example, each new
executor receives an existing configuration \citep{AHE,HarnessCompass,ADAS,AFlow}.
A system that accumulates routines across tasks can also benefit from
the order in which it encounters them \citep{AgentWorkflowMemory,KangHCL2026}.
Comparing a frozen copy with an updating copy on the same task sequence
would isolate the contribution of those updates. Repeating the comparison
under several orders would show how much it depends on that sequence.

A different ambiguity arises in search. Running an optimizer
separately on each model establishes that the procedure can be applied
in several settings \citep{RethinkingHE,HarnessX}. It leaves open whether
starting from the previous harness would save work. Regeneration also
requires accounting for the effort spent synthesizing and validating
target software \citep{AI4AI,JITAgent,MASGPT,zhang2025maas}. For joint
updates, we found no Tier~1 comparison that evaluates the combination
against both model-only and harness-only updates at matched budgets
\citep{HELIX,MultiHarnessRL}. These differences preclude a ranking of the
five regimes by efficiency.

\subsection{What Explains Success and Failure?}
\label{sec:enablers}\label{sec:failure-modes}

An ablation during search can explain why a particular candidate
survived selection. To establish that the same design choice improves
transfer, an evaluator must repeat the ablation on the target.

\paragraph{Which parts can be reproduced?}
Explicit module boundaries let developers recreate a configuration.
The HELIX portfolio in F4 records sessions, hooks, and tools in a
lockfile \citep{HELIX}. Separating retrieval from execution let
Meta-Harness reuse the program in F3 across four new models
\citep{MetaHarness}. In each case, a developer could replace one module while keeping
the rest of the deployed configuration fixed.

\paragraph{Selection feedback and task specificity.}
Restrictions on candidate edits and access to execution traces
influence which candidates survive search. In HarnessCompass, filtering
edits tied to individual repositories or instances increased held-out
Pass@1 on the source model from $51.6\%$ to $58.4\%$ \citep{HarnessCompass}.
In Meta-Harness, median candidate accuracy increased from $34.6\%$ with
code and scores to $50.0\%$ with raw traces. On nine unseen classification
datasets, the selected system achieved $73.1\%$ against a baseline of
$70.2\%$ \citep{MetaHarness}. Filtering constrains what can be encoded in a candidate, while traces
expose more information about its failures. Either intervention could
improve selection on the source tasks alone. Carrying the candidates
from both arms of each ablation to the same held-out targets would
show whether the selection advantage survives the move.

\paragraph{Verification and component interaction.}
AHE and AgentOptimizer check the expected effects of proposed edits and
support rollback when regressions occur
\citep{AHE,zhang2024agentoptimizer}. HarnessCompass instead examines
interactions between changes to executable structure and behavioral
guidance by optimizing them separately and reconciling conflicts during
integration. Its $R^3$ integration increased held-out Pass@1 from
$55.8\%$ to $60.4\%$ with fewer search iterations \citep{HarnessCompass}.
The cross-model evaluation concerns the integrated harness. Isolating
the effect of rollback or reconciliation on transfer would require
corresponding target comparisons.

These examples also illustrate why a catalogue of potential failures
needs to distinguish observations from precautions. A decline after
replaying a stored procedure is an observed loss \citep{BreakItDown}.
A filter that rejects repository names documents a precaution against
memorization \citep{HarnessCompass}. Its presence alone says little
about how often memorization would have occurred. Appendix~\ref{app:failure-catalog}
records these roles separately for seven risks, including errors in
how a study interprets the scope of its findings.

\subsection{Coverage and Reporting Gaps}
\label{sec:evidence-missing}

The sparsest regions of Figure~\ref{fig:matrix} concern changes to
the environment and to the software over time. Applying a generator across domains
\citep{HarnessDev,zhao2026a2flow} provides limited evidence about the
same artifact operating across action modalities, sandboxes, or runtimes.
Complete harness evaluations rarely isolate the contributions of
tool schemas, online updates to skill libraries \citep{BreakItDown}, or
changes to individual workflow steps. Recent work on continual
harness learning and drift \citep{KangHCL2026,KeEvoHarnessBench2026}
leaves open whether safeguards persist across model releases. None of
the Tier-1 studies directly evaluates this property (\S\ref{sec:agenda-safe}).

\begin{figure}[htbp]
\centering
\BeginAccSupp{method=escape,Alt={Of 35 studies, 22 fully report a held-out evaluation, 21 a configuration, 17 a cross-family model comparison, 10 an inference budget comparison, 8 a cross-benchmark comparison and 4 variation across independent runs.}}%
\includegraphics[width=0.96\linewidth]{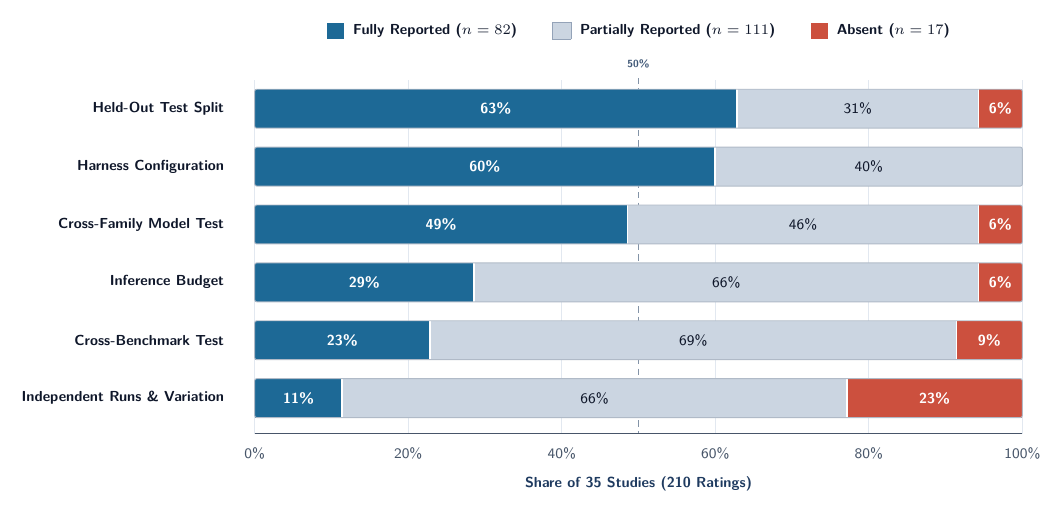}\EndAccSupp{}
\caption{\textbf{What the 35 studies report.} Each bar represents one
criterion. The percentages refer to studies, including those without
a target comparison in the matrix, and are rounded independently.}
\label{fig:audit}
\end{figure}

Even within a single comparison, unequal inference allowances and
run-to-run variation can change the margin. Figure~\ref{fig:audit} and
Table~\ref{tab:audit} summarize the evidence on both issues across all
35 studies.

\begin{table}[htbp]
\centering
\caption{\textbf{Reporting in the full audit and in studies with target comparisons.}
The first four columns of results describe all 35 studies. The last
gives the number with full reporting among the 17 that supply target
comparisons. Appendix~\ref{app-c-definitions} defines each criterion.}
\label{tab:audit}
{\footnotesize
\setlength{\tabcolsep}{4pt}
\begin{tabular}{@{}lrrrrr@{}}
\toprule
Criterion & Full & Partial & Absent & Full (\%) & Full among 17 \\
\midrule
Held-out evaluation & 22 & 11 & 2 & 63\% & 12/17 \\
Harness configuration & 21 & 14 & 0 & 60\% & 11/17 \\
Cross-family comparison & 17 & 16 & 2 & 49\% & 11/17 \\
Inference budget alignment & 10 & 23 & 2 & 29\% & 5/17 \\
Cross-benchmark comparison & 8 & 24 & 3 & 23\% & 6/17 \\
Independent runs and variation & 4 & 23 & 8 & 11\% & 2/17 \\
 
\bottomrule
\end{tabular}}
\end{table}

Ten of the 35 studies document matched inference budgets or normalize
for cost. Among the 17 studies with target comparisons, five do so.
For example, \citet[Appendix~B.2]{YangOneRecipe2026} cap every rollout
at 80 steps or \$1.50, whichever comes first. The budget column captures
this limit on inference. It leaves open how many candidates each
developer could test before selecting a harness.

AFlow reports a mean over three executions of each workflow
\citep[Table~2]{AFlow}. Repeating the search that selected the workflow
could produce a different program, even if repeated executions of
the original gave identical scores. Four studies quantify variation
across independent runs under the criterion in
Appendix~\ref{app-c-definitions}. Another 23 provide partial information,
including intervals obtained by resampling tasks, and eight provide none.

\paragraph{Sensitivity to reporting requirements.}
At the median reporting score of eight, 14 of the 22 target records
remain, covering seven of the twelve observed cells
(Table~\ref{tab:coverage}). Lowering the cutoff to seven restores
four records and three cells. Both cutoffs retain the two numerical
comparisons in F1. HarnessCompass scores eight and AHE eleven.

Requiring a held-out test for the particular transfer changes which
results qualify. AHE reports a held-out test on a different benchmark,
but its cross-model result in row~7 uses the development tasks.
HarnessCompass reports the cross-model gain separately on 450 unseen
tasks. Requiring both a study-level and a comparison-level holdout
leaves 11 records from ten studies, with only HarnessCompass contributing
a numerical gain to F1.

\begin{table}[htbp]
\centering
\caption{\textbf{Coverage under alternative reporting requirements.}
Contributors supply at least one eligible target record. The final
row requires a held-out test in both the study and the record. The
last column counts studies with numerical gains for complete
harnesses transferred across families in the matrix.}
\label{tab:coverage}
{\footnotesize
\setlength{\tabcolsep}{4pt}
\begin{tabular}{@{}lrrrrrr@{}}
\toprule
Requirement & Studies & Contributors & Records & Frozen & Cells & F1 gains \\
\midrule
All studies & 35 & 17 & 22 & 15 & 12 & 2 \\
Score $\geq 7$ & 27 & 14 & 18 & 14 & 10 & 2 \\
Score $\geq 8$ & 18 & 12 & 14 & 14 & 7 & 2 \\
Held-out test fully reported & 22 & 12 & 14 & 13 & 8 & 2 \\
Inference budget fully reported & 10 & 5 & 6 & 6 & 3 & 1 \\
Held-out test for both & 22 & 10 & 11 & 10 & 7 & 1 \\
 
\bottomrule
\end{tabular}}
\end{table}

\subsection{Threats to Validity}
\label{sec:threats-to-validity}

\paragraph{Classification and comparability.}
We retain a joint label when several components change together.
The agreement estimate covers the four primary fields of the 46 records
(Appendix~\ref{app:coding-schema}) and excludes the study-level reporting
scores. Even comparisons with the same label can differ in baselines,
timeouts, or inference limits. We preserve the reported units and distinguish success per
task from success per attempt. Public benchmarks may also overlap
with the training data of newer models
\citep{SWEbench,KapoorAgentsThatMatter2024}.

\paragraph{Scope and selection.}
The two studies in F1 concern coding agents. The prompt and retrieval
results in F2 and F3 concern different tasks and models, so their gains
cannot establish a general ranking of components. Transfer directions within each panel
of Table~\ref{tab:directions} share models and tasks. The four domains
in Table~\ref{tab:matched-search} come from one study. We count wins
within each panel and assess replication across independent studies.

The audit covers studies identified by the searches in
Appendix~\ref{app-coverage}. Indexing delays in OpenAlex and Semantic
Scholar may have limited coverage of recent software engineering
publications. We did not search ACM Digital Library and IEEE Xplore
directly. SEAGym illustrates the effect of search scope. It falls
within the audit dates but entered the paired analysis through a
separate search \citep{SEAGym}. Its gains and losses across model
pairs caution against generalizing the two positive coding results
in F1 to other settings.

The versions reviewed were preprints for 29 of 35 audited studies
and 17 of 21 coded studies. Requiring a reported quantitative comparison
can favor settings in which researchers obtained a positive result.
The corpus also contains null and negative outcomes
\citep{PE2PromptEngineer2023,BattleGollapudi2024,GuptaNoSuperiorHarness2026}.
The extraction covers selected comparisons within papers, so the
matrix describes the distribution of those comparisons. It cannot
estimate how often an arbitrary harness will transfer successfully.


\section{Evaluating the Value of Harness Reuse}
\label{sec:measuring}

A developer with ten rounds of search can spend them revising an
existing harness or building a replacement. Either route may improve
on the initial configuration. To estimate the value of prior work,
the developer needs to compare the two routes under the same limits
on feedback and computation.

\begin{figure}[htbp]
\centering
\BeginAccSupp{method=escape,Alt={Two-phase workflow diagram of the seven-step FT-Eval protocol separated by a central Information Firewall: Phase I covers Steps FT-1 through FT-4 on adaptation and validation splits, while Phase II covers Steps FT-5 through FT-7 on the locked test split with matched inference budgets and no-reuse controls.}}%
\includegraphics[width=\linewidth]{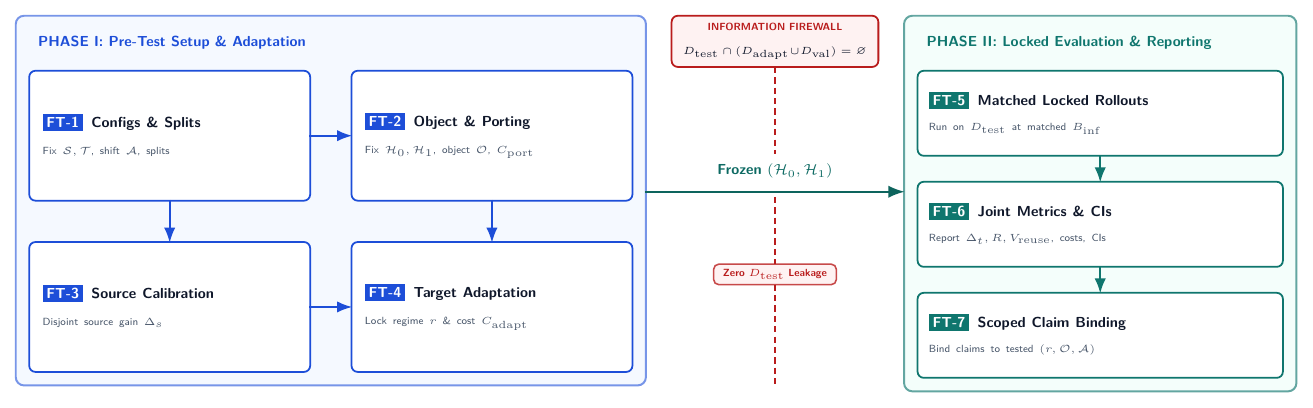}\EndAccSupp{}
\caption{\textbf{The seven steps of FT-Eval.}
Phase~I (FT-1--FT-4) specifies the configurations, artifact, porting
procedure, source gain, and adaptation budget. Only $D_{\mathrm{adapt}}$
and $D_{\mathrm{val}}$ can inform target development. The information
barrier reserves $D_{\mathrm{test}}$ for Phase~II (FT-5--FT-7), which
compares the final systems under matched budgets and reports the scope
and uncertainty of the estimates.}

\label{fig:ft-eval}
\end{figure}

We propose the \emph{Fair-Transfer Evaluation Protocol} (FT-Eval)
for this comparison (Figure~\ref{fig:ft-eval}). Before development,
the evaluator specifies which artifacts and observations each route
can use. Both resulting systems face the same independent test tasks.
Even a parser fix chosen after inspecting a failure uses information
from that task, which can no longer serve as an independent test of
the revised system.

\subsection{Which Comparison Answers the Question?}
\label{sec:existing-protocols}\label{sec:evaluation-confounds}

Factorial evaluations such as HAL and Harness-Bench measure how scores
vary across models and harnesses \citep{HAL,HarnessBench}. Independent
task splits or rollout pools test whether a selected improvement
survives beyond the observations used to choose it
\citep{RethinkingHE,MultiHarnessRL}. To assess reuse, the evaluator must
also identify which artifact was carried from source to target. AHE
and HarnessCompass do so by deploying a previously selected harness
on another model \citep{AHE,HarnessCompass}. If the experiment permits
further optimization, the origin of the final artifact alone cannot
establish the benefit of that starting point.

\begin{definition}[Fair transfer comparison]\label{def:fair-transfer}
The alternatives run on the same target instances with the same
evaluator and a common baseline. The experiment matches inference
allowances within a declared tolerance or compares outcomes at a
common cost. It reports the randomization procedure and run counts.
\end{definition}

The AFlow comparison in Section~\ref{sec:workflow-selection} shows
why the comparator must also be fixed in advance. Against direct
generation it measures the advantage of adding a workflow. Against
self-consistency it asks whether the workflow improves on a strategy
that already samples several solutions. A cost comparison would require
the same inference allowance or an explicit cost adjustment in each case.

The reporting audit uses a $5\%$ tolerance for inference budgets
(Appendix~\ref{app-c-definitions}). Estimating the value of reuse under
adaptation requires matching development opportunities as well. Equal
token caps at test time do not account for the candidates rejected
during search.

\subsection{Deployment Gain and the Value of Reuse}
\label{sec:source-target-gain}\label{sec:value-of-reuse}

Let $\mathcal{H}_0$ be the baseline, $\mathcal{H}_1$ the intervention
selected at the source, and $\mathcal{H}_{\mathrm{reuse}}(b)$ the system
obtained from it with target adaptation budget $b$. For a generator,
the reusable object is the procedure that produces the target system.
We reserve $D_{\mathrm{test}}$ for final evaluation. Adaptation and
validation data may inform development and selection, subject to
\begin{equation}
\label{eq:data-roles}
D_{\mathrm{test}} \cap (D_{\mathrm{adapt}} \cup D_{\mathrm{val}}) = \varnothing.
\end{equation}
Write $P_s(\mathcal{H})$ and $P_t(\mathcal{H})$ for performance at
the source and target of Eq.~\eqref{eq:source-target}, measured under
matched inference allowances within each setting. The source evaluation
uses a split $T_s^{\mathrm{eval}}$ independent of source search and
selection. The target evaluation uses the locked test tasks.

\begin{definition}[Source and target gains]
\label{def:source-gain}\label{def:target-gain}\label{def:transfer-gain}
The source gain estimates the improvement achieved before transfer.
The target gain estimates the improvement after deployment at budget $b$.
\begin{align}
\gain_s &= P_s(\mathcal{H}_1)-P_s(\mathcal{H}_0),\\
\gain_t(b) &= P_t(\mathcal{H}_{\mathrm{reuse}}(b))-P_t(\mathcal{H}_0).
\end{align}
\end{definition}

For an adaptive system, a second alternative starts from $\mathcal{H}_0$
or a generic target configuration. This development process has access
to the same adaptation and validation data, feedback, stopping rule,
and resource limits. It has no access to the source artifact or to state
derived from it. We define the \emph{value of reuse} at budget $b$ as
\begin{equation}
\label{eq:reuse-value}
V_{\mathrm{reuse}}(b)=P_t(\mathcal{H}_{\mathrm{reuse}}(b))
 -P_t(\mathcal{H}_{\mathrm{no\text{-}reuse}}(b)).
\end{equation}
For frozen deployment with $\mathcal{H}_{\mathrm{no\text{-}reuse}}(0)
=\mathcal{H}_0$, the two target contrasts coincide. With adaptation,
their difference has a direct interpretation.
\begin{equation}
\label{eq:gain-attribution}
\gain_t(b)-V_{\mathrm{reuse}}(b)
= P_t(\mathcal{H}_{\mathrm{no\text{-}reuse}}(b))-P_t(\mathcal{H}_0).
\end{equation}
The right-hand side is the gain available from independent development.
If the two systems attain the same score, the estimated value of reuse
at that budget is zero even when both substantially improve on the
baseline. Reuse may still reduce the budget needed to reach
that level of performance (Section~\ref{sec:budget-response-curves}).

\subsubsection{What the starting harness contributes}
\label{sec:target-search}

A coding experiment illustrates why the two differences can have
opposite signs. \citet[Table~6]{SelfImprovementMemory} developed a
harness with Claude Opus~5.5 and continued the search with Gemini~3.8
Flash. On the held-out coding tasks, the transferred harness improved
from $13.94$ to $18.18$. A parallel search from the initial harness
improved from $16.36$ to $19.39$. The first search gained $4.24$
points from its own starting position. It finished $1.82$ points above
the unadapted seed and $1.21$ points below the independently developed
alternative. The $3.03$ points separating these last two estimates are
precisely the gain from independent development in
Eq.~\eqref{eq:gain-attribution}.

\begin{table}[htbp]
\centering
\caption{\textbf{What changes when the starting harness changes?}
Scores are reported on the held-out tasks in each domain
\citep[Table~6]{SelfImprovementMemory}. $R_0$ and $R$ denote the
transferred harness before and after target search. $C$ is the result
of search from the seed. Two further searches start from the same
transferred harness and retain either problem descriptions alone
($P$) or the full record of problems, edits, and outcomes ($M$).
Differences use each domain's own scale.}
\label{tab:matched-search}
{\footnotesize
\setlength{\tabcolsep}{5pt}
\begin{tabular}{@{}lrrrrrrrr@{}}
\toprule
Domain & $R_0$ & $R$ & $C$ & $P$ & $M$ & $R-R_0$ & $R-C$ & $M-C$ \\
\midrule
Coding & 13.94 & 18.18 & 19.39 & 20.61 & 21.82 & $+4.24$ & $-1.21$ & $+2.43$ \\
Classification & 77.72 & 80.20 & 82.72 & 81.32 & 83.80 & $+2.48$ & $-2.52$ & $+1.08$ \\
Workspace & 68.41 & 73.42 & 82.98 & 79.22 & 84.75 & $+5.01$ & $-9.56$ & $+1.77$ \\
Engineering & 34.78 & 42.61 & 40.87 & 46.96 & 50.43 & $+7.83$ & $+1.74$ & $+9.56$ \\
 
\bottomrule
\end{tabular}}
\end{table}

All four searches that reused the harness alone improved on their
starting scores (Table~\ref{tab:matched-search}). Only in engineering
did this strategy overtake independent development. Retaining the
diagnoses of earlier problems also put coding ahead. With the full
record of problems, edits, and outcomes, the search finished ahead
in all four domains. The largest change in the comparison occurred
in the workspace tasks, where a deficit of $9.56$ points became a
lead of $1.77$. The system updated its memory during target search,
so the comparison includes both inherited information and the use
of new observations.

When the dataset changed and the model stayed fixed, starting from
the transferred harness alone led to three wins, one tie, and two
losses against independent development across six settings. The
system with memory finished ahead in all six
\citep[Table~5]{SelfImprovementMemory}. Two settings in coding and
two in classification differ in the choice of seed. Counting settings
preserves that variation without treating them as independent studies.

Each search allowed ten rounds of five proposals, with a separate
evaluation allowance of five rollouts per task. Matching proposal
counts controls how often the optimizer can suggest a change. Some
proposals can be rejected before execution, and the remaining candidates
can differ in runtime and token use \citep[Section~4.1]{SelfImprovementMemory}.
The differences above estimate an advantage at a particular search
allowance. Estimating the advantage at equal expenditure requires
measuring those costs.

\subsection{How Much of the Source Gain Persists?}
\label{sec:retention-ratio}

A different question arises when deciding whether an observed source
gain is likely to persist. A source score measured during search
($\gain_s^{\mathrm{dev}}$) is sensitive to selection. In HarnessCompass,
the source gain was $12.0$~pp on the 50 search tasks and $8.8$~pp on
the 450 held-out tasks \citep{HarnessCompass}. Only the latter provides
a candidate denominator for retention.

For the same intervention and comparable outcomes, we define retention
at a specified adaptation budget as
\begin{equation}
\label{eq:retention}
R(b)=\frac{\gain_t(b)}{\gain_s}.
\end{equation}
We require a positive, independently estimated source gain. For outcomes
expressed in percentage points we use a lower confidence bound above $4$~pp,
twice the descriptive threshold in Section~\ref{sec:matrix-methodology},
as a stability convention. A small or uncertain denominator can make
the ratio misleading even when the target gain is well measured.
In such cases, the two absolute gains are more informative.
When $\gain_s>0$ and $\gain_t(b)<0$, the intervention has lost its
source advantage and falls below the target baseline
\citep{PanYangTransferLearning,ZhangNegativeTransfer2022}.

An alternative denominator answers a different question. In the
cross-language study by \citet[Figure~7]{YangOneRecipe2026}, the
authors divide the gain of a transferred harness by the gain from
developing a harness directly for the \emph{target} language. For the
same JavaScript harness, their ratio $\rho$ is $1.32$ on C++ and
$-2.30$ on TypeScript. These values compare reuse with local development
for each target. Computing $R(b)$ in Eq.~\eqref{eq:retention}
would require an independent estimate of the gain on JavaScript.
The matrix therefore reports $\rho$ in the original study's units.

A joint bootstrap propagates uncertainty in both gains, preserving
pairing when the same instances appear at source and target. For multiple
targets, we report the gains and eligible ratios separately and specify
the weights used for any summary. Averaging ratios and taking the ratio
of two averages generally yield different results.

On a bounded success scale, a stronger baseline leaves less room for
improvement, as in the retrieval comparison in F3. For a success rate below one,
the following quantity gives the fraction of the remaining gap closed
by the intervention.
\begin{equation}
\label{eq:headroom-normalised}
\gain_t^{\mathrm{headroom}} \;=\;
\frac{\gain_t}{1 - P_t(\mathcal{H}_0)}.
\end{equation}

Here and below, $\gain_t$ denotes the gain at the reported budget.
This normalization uses proportions for both terms. It is undefined
at a perfect baseline and can be unstable close to that limit. The
absolute gain and the underlying counts remain necessary.

\subsection{Accounting for Work at the Target}
\label{sec:adaptation-budgeted}

\subsubsection{Porting, feedback, and unsuccessful attempts}
\label{sec:failed-attempts-count}\label{sec:information-access-cost}
\label{sec:compatibility-rewrites}\label{sec:compatibility-porting}

A tool call may have to be translated to a different API format
before it can run. We record the effort as porting cost $C_{\mathrm{port}}$
when the translation is required for execution, preserves the behavior
of the artifact, and is determined without target performance feedback.
A frozen deployment can therefore have a nonzero porting cost. If a
developer tries several translations and selects one using validation
scores, that work contributes to adaptation.

For adaptation we distinguish the resources allocated
$B_{\mathrm{adapt}}^{\mathrm{alloc}}$ from the amount consumed
$C_{\mathrm{adapt}}$. We record both quantities for optimization steps,
labeled examples, trajectories, model calls, tool calls, tokens, elapsed
time, and human effort. Consumption includes failed executions, rejected
candidates, manual inspection, and validation used in selection.
The feedback available during each attempt also matters. A binary test
result, a compiler trace, and a reference patch can lead to different
revisions at the same computational cost. Final test outcomes remain
unavailable throughout development.

\subsubsection{How reuse changes the budget needed}
\label{sec:budget-response-curves}

A developer with limited time may prefer an initialization that reaches
a useful accuracy quickly, even if independent development eventually
catches up. Evaluating both alternatives at several budgets reveals
whether the advantage persists. At each budget $b$, the vertical gap
between their performance curves is $V_{\mathrm{reuse}}(b)$. At a fixed
performance level, the horizontal gap gives the saving in a specified
resource, provided the other resource limits remain fixed. The cost of
discovering the source artifact is reported separately.

\subsubsection{Inference cost and deployment volume}
\label{sec:efficiency-aware}

Additional retries, longer contexts, and repeated verification can
improve accuracy without any change to the underlying decision rule
\citep{KapoorAgentsThatMatter2024,ScaffoldEffect}. We record the
per-instance limits on tokens, latency, model calls, tool calls,
sandbox compute, and monetary cost, along with actual consumption.
\begin{equation}
\label{eq:inference-budget-vector}
B_{\mathrm{inf}}^{\mathrm{alloc}} =
\bigl(B_{\mathrm{tokens}},\,B_{\mathrm{latency}},\,B_{\mathrm{model}},\,
B_{\mathrm{tool}},\,B_{\mathrm{compute}},\,B_{\mathrm{cost}}\bigr),
\qquad
C_{\mathrm{inf}} \preceq B_{\mathrm{inf}}^{\mathrm{alloc}}.
\end{equation}
Fair comparisons match $B_{\mathrm{inf}}^{\mathrm{alloc}}$ across $\mathcal{H}_0$,
$\mathcal{H}_{\mathrm{reuse}}(b)$, and $\mathcal{H}_{\mathrm{no\text{-}reuse}}(b)$ (reporting tokens
per evaluated and per solved task) or compare accuracy at several common cost
levels \citep{KapoorAgentsThatMatter2024}. A lower token count can matter even
when the change in accuracy is small, as in AHE's SWE-bench Verified
comparison \citep{AHE}. To translate that observation into a deployment
decision, first express all costs in the same units. Suppose accuracy is
maintained ($\gain_t\ge 0$) and the saving per query is
$\Delta c_{\mathrm{inf}}=c_{\mathrm{inf}}(\mathcal{H}_0)-c_{\mathrm{inf}}(\mathcal{H}_{\mathrm{reuse}}(b))>0$.
The break-even volume for this deployment is
\begin{equation}
\label{eq:breakeven-horizon}
N^* \;=\; \frac{c_{\mathrm{port}} + c_{\mathrm{adapt}}}{\Delta c_{\mathrm{inf}}}.
\end{equation}
This calculation assumes stable per-query costs over the deployment period.
If the new harness costs as much or more per query, inference savings alone
cannot recover a positive upfront expense.

\subsection{Statistical Reliability}
\label{sec:statistical-reliability}

Uncertainty depends on what would vary if the comparison were repeated
\citep{Agarwal2021}. For a fixed artifact, we recommend at least three
independent seeded runs per condition, including runs of the unchanged
baseline. Revisiting only previous failures can make an ineffective
change appear useful. In a game-coaching study, an unchanged system
recovered on $38.4\%$ of previously failing turns when rerun
\citep{LiuTactiNavi2026}.

For differences on the same tasks, a paired bootstrap preserves the
relationship between the two outcomes. When tasks share a repository
or environment, resampling at that level accounts for dependence.
Reporting subgroup counts alongside rates makes the size of a reversal
visible, as in the two repositories in F5. For a generator, the unit of
replication also includes the search that produced the software.
Repeated runs of one selected harness only measure variability conditional
on that selection.

\subsection{Applying FT-Eval}
\label{sec:ft-eval-protocol}

The seven steps in Figure~\ref{fig:ft-eval} separate choices that can
influence the selected artifact from measurements taken after selection.
Steps 1--4 define what a developer can learn from the target. Steps 5--7
determine which claims the resulting comparison supports.

\begin{enumerate}[leftmargin=*, label=\textbf{FT-\arabic*.}]
    \item \textbf{Configurations and data splits.} Specify source and
    target configurations $\widetilde{\sourcecfg}$ and $\widetilde{\targetcfg}$,
    including checkpoints, benchmarks, sandboxes, runtimes, and timestamps.
    Identify the shift $\mathcal{A}$ and the disjoint target partitions
    $(D_{\mathrm{adapt}},D_{\mathrm{val}},D_{\mathrm{test}})$ in
    Eq.~\eqref{eq:data-roles}.
    \item \textbf{Baseline and artifact.} Describe $\mathcal{H}_0$,
    $\mathcal{H}_1$, and the boundary of $\mathcal{O}$ in sufficient detail
    for reconstruction. Record deterministic translations made without
    performance feedback as $C_{\mathrm{port}}$. Changes selected using
    target outcomes contribute to $C_{\mathrm{adapt}}$.
    \item \textbf{Source gain.} Estimate $\gain_s$ on a source evaluation
    split $T_s^{\mathrm{eval}}$ independent of search and selection whenever
    retention $R$ is reported. Label estimates obtained during search as
    $\gain_s^{\mathrm{dev}}$.
    \item \textbf{Adaptation and feedback.} Specify the regime $r$, permitted
    feedback, stopping rules, and allocation $B_{\mathrm{adapt}}^{\mathrm{alloc}}$
    before adaptation. Record realized costs $C_{\mathrm{adapt}}$ for all
    candidates, including failed and rejected attempts, before final testing.
    \item \textbf{Independent target evaluation.} Evaluate $\mathcal{H}_0$
    and $\mathcal{H}_{\mathrm{reuse}}(b)$ on $D_{\mathrm{test}}$ under matched inference limits
    $B_{\mathrm{inf}}^{\mathrm{alloc}}$. For claims about the value of
    reuse $V_{\mathrm{reuse}}$ under adaptation, include a matched control
    $\mathcal{H}_{\mathrm{no\text{-}reuse}}$ developed without the source artifact.
    \item \textbf{Estimates and uncertainty.} Report $\gain_s$ and $\gain_t$,
    retention $R$ when gains are commensurate and the denominator is stable,
    and $\gain_t^{\mathrm{headroom}}$ near the performance ceiling. Report
    porting cost and both allocated and consumed resources for adaptation
    and inference. Include paired or seed-based confidence intervals and
    results by subgroup.
    \item \textbf{Scope of inference.} Identify $(\mathcal{O},\mathcal{A},r)$
    in result tables and captions. Distinguish evidence for one directional
    comparison from evidence for a composite shift or a set of targets.
\end{enumerate}

\subsubsection{What can be inferred from published comparisons?}
\label{sec:corpus-relationship}

The parallel searches in Table~\ref{tab:matched-search} make the
alternative use of a development budget observable. Three studies in
the reporting audit illustrate what can still be learned when one of
the comparisons is missing (Table~\ref{tab:ft-eval-worked}). HarnessCompass provides a source gain of $8.8$~pp
and a target gain of $3.4$~pp on the same held-out tasks
\citep{HarnessCompass}. Their point estimates give $3.4/8.8\approx0.39$.
The available uncertainty information does not establish whether the
source gain satisfies the stability criterion in
Section~\ref{sec:retention-ratio}. We therefore treat the quotient as
descriptive and do not report a retention estimate under FT-Eval.

In \citet{RethinkingHE}, separate searches on each model allow a test
of generalization to fresh tasks within each model. There is no shared
artifact whose gain could be followed across models. AI4AI, in turn,
uses one model to construct scaffolds for others \citep{AI4AI}. The
result measures the performance of the generated system. Estimating
the advantage of access to the generator would require a target-only
development process with comparable resources. These retrospective comparisons leave the prospective evaluation of
FT-Eval open.

\begin{table}[htbp]
\centering
\caption{\textbf{Applying FT-Eval to three published studies.}
The same reporting fields reveal different limits on inference.
\texttt{NR} indicates that a required quantity could not be recovered
from the report.}
\label{tab:ft-eval-worked}
{\scriptsize
\setlength{\tabcolsep}{4pt}
\begin{tabular}{@{}L{0.17\linewidth}L{0.25\linewidth}L{0.25\linewidth}L{0.25\linewidth}@{}}
\toprule
\textbf{FT-Eval Step} & \textbf{HarnessCompass} \citep{HarnessCompass} & \textbf{RethinkingHE} \citep{RethinkingHE} & \textbf{AI4AI} \citep{AI4AI} \\
\midrule
\textbf{FT-1} Configs, shift \& splits & GPT-5.4 $\to$ Claude-Sonnet-4.6 ($\mathrm{A2}$) on SWE-bench Verified; 50 search / 450 locked test & Same-model evaluation ($\mathrm{A0}$) on Terminal-Bench~2.1; 45 train / 10 val / 34 test & GPT-5.5 builder $\to$ GPT-5.4-mini ($\mathrm{A2}^*$) on four theory-of-mind benchmarks \\
\textbf{FT-2} Object, $\mathcal{H}_0$ \& $C_{\mathrm{port}}$ & $H[\mathrm{L6}]$ structural+guidance bundle vs.\ Claude seed; $C_{\mathrm{port}}$ \texttt{NR} & Evolved $H[\mathrm{L6}]$ vs.\ initial harness on test tasks ($C_{\mathrm{port}}=0$) & Generator $G_\phi$ synthesizing target code scaffold vs.\ vanilla executor \\
\textbf{FT-3} Independent $\gain_s$ & $+8.8$~pp on GPT-5.4 held-out split ($+12.0$~pp on search split) & Separate search per model. No shared source harness for transfer & Builder-side $\gain_s$ not commensurate (builder $\neq$ target executor) \\
\textbf{FT-4} Regime \& $C_{\mathrm{adapt}}$ & \textbf{Frozen} ($C_{\mathrm{adapt}}=0$). Five source search rounds & Separate search per model with matched feedback budgets & \textbf{Regenerated}; target validation feedback used, eight-dimensional $C_{\mathrm{adapt}}$ \texttt{NR} \\
\textbf{FT-5} Locked test \& $V_{\mathrm{reuse}}$ & Locked 450-task test; frozen comparison with seed & Locked 34-task test; unit-test access controlled across arms & Partial split isolation; no matched target-only $\mathcal{H}_{\mathrm{no\text{-}reuse}}$ search arm \\
\textbf{FT-6} Metrics, cost \& CIs & Gain $+3.4$~pp. Point ratio $0.39$ only. $C_{\mathrm{inf}}$ and seed CI \texttt{NR} & Same-model test gains of $+1.2$ and $0.0$~pp (mean $+0.6$~pp) & Best $+42.3$~pp, mean $+27.5$~pp over 57 builds. Within-setting SD reported. $C_{\mathrm{inf}}$ \texttt{NR} \\
\textbf{FT-7} Scoped claim & Frozen $\mathrm{A2}$ transfer with repository losses & Within-model generalization on fresh tasks & Regeneration by a stronger builder ($\mathrm{A2}^*$) \\
\bottomrule
\end{tabular}}
\end{table}

\subsection{Minimum Reporting Standard}
\label{sec:minimum-reporting}

A report should make it possible to reconstruct the comparison on
which its main claim rests (Table~\ref{tab:reporting-checklist}).
\phantomsection\label{sec:mandatory-reporting}\emph{Mandatory} items apply to
every transfer paper (items 1--6).
\phantomsection\label{sec:claim-dependent-reporting}\emph{Claim-Conditional}
items apply whenever held-out, adaptive-reuse, or broad portability claims
are asserted (items 7--9).
\phantomsection\label{sec:recommended-reporting}\emph{Recommended} diagnostics
cover component attribution, safety, and durability (items 10--12).

\begin{table}[htbp]
\centering
\caption{\textbf{Reporting requirements by claim.}
Items 1--6 describe every comparison, items 7--9 depend on its scope,
and items 10--12 provide additional diagnostics.}
\label{tab:reporting-checklist}
{\scriptsize
\setlength{\tabcolsep}{4.5pt}
\begin{tabular}{@{}L{0.15\linewidth}L{0.23\linewidth}L{0.56\linewidth}@{}}
\toprule
\textbf{Tier} & \textbf{Checklist Item} & \textbf{Minimum Reconstructable Disclosure} \\
\midrule
\textbf{Mandatory} & 1. Configurations \& splits & Exact $\widetilde{\sourcecfg},\widetilde{\targetcfg}$ checkpoints/versions, shift set $\mathcal{A}$, and $(D_{\mathrm{adapt}},D_{\mathrm{val}},D_{\mathrm{test}})$ sizes/provenance. \\
(all claims) & 2. Object, $\mathcal{H}_0$ \& porting & Reconstructable $\mathcal{H}_0,\mathcal{H}_1$, boundary $\mathcal{O}$, deterministic shim specification, and $C_{\mathrm{port}}$. \\
 & 3. Source \& target effects & $(\gain_s,\gain_t)$, independence status of $T_s^{\mathrm{eval}}$, headroom $\gain_t^{\mathrm{headroom}}$ near ceilings, and $R$ where valid. \\
 & 4. Regime and costs & Pre-declared regime $r$, exposed feedback signals, stopping rule, and eight-dimensional $(B_{\mathrm{adapt}}^{\mathrm{alloc}},C_{\mathrm{adapt}})$ including failed trials. \\
 & 5. Inference efficiency & Allocated $B_{\mathrm{inf}}^{\mathrm{alloc}}$ and realized $C_{\mathrm{inf}}$ (tokens, calls, latency, $\$$) per evaluated and solved task, plus $N^*$ if applicable. \\
 & 6. Statistical uncertainty & Replication unit (seeds, paired tasks, searches), $n_{\mathrm{runs}}\ge 3$, CIs on $\gain_t$, and multi-target aggregation weights. \\
\midrule
\textbf{Conditional} & 7. Test independence & \emph{If claiming held-out generalization:} describe how test tasks were withheld during porting, tuning, selection, and stopping. \\
(claim-triggered) & 8. No-reuse comparator & \emph{If claiming $r\neq\text{frozen}$ reuse value:} report $V_{\mathrm{reuse}}(b)$ vs.\ matched $\mathcal{H}_{\mathrm{no\text{-}reuse}}(b)$. \\
 & 9. Range of targets & \emph{If claiming ``model-agnostic'' / ``cross-domain'':} evaluate multiple families or domains. Limit the claim to the settings tested. \\
\midrule
\textbf{Recommended} & 10. Component ablations & Leave-one-out target-side ablations isolating constituent layers inside $C[\mathrm{L}_i{+}\mathrm{L}_j]$ or $H[\mathrm{L6}]$. \\
(diagnostics) & 11. Failure \& safety strata & Per-repository/stratum deltas, failure-fingerprint shifts, and post-transfer $\mathsf{V}/\mathsf{G}$ safety-invariant checks. \\
 & 12. Temporal checkpoints & Forward-chained re-evaluation across $\ge 2$ subsequent model or API releases ($\mathrm{A6}$). \\
\bottomrule
\end{tabular}}
\end{table}

A report can specify precisely how much an integrated system gained
and still leave the role of a verifier unresolved. To isolate its contribution, an
evaluator needs to vary the verifier while holding the tools, retry policy,
and other settings fixed. The scope of a transfer study therefore depends
in part on how the harness was built.

\section{Implications for Harness Design}\label{sec:implications}

Why did the transferred harness in HarnessCompass lose ground on
\texttt{pytest} \citep{HarnessCompass}? A model might issue a different
command, a tool might interpret it differently, or the controller might
stop after the first failed test. An execution trace can locate the
first divergence. Testing its effect requires a way to change one
component at a time (Table~\ref{tab:design-guidelines}).

\begin{table}[htbp]
\centering
\caption{\textbf{Design choices and the evidence they make accessible.}
The relevant functions follow Table~\ref{tab:etclovg-crosswalk}.
The proposed checks distinguish explanations that the observations
alone leave open.}
\label{tab:design-guidelines}
{\footnotesize
\setlength{\tabcolsep}{4pt}
\renewcommand{\arraystretch}{1.18}
\begin{tabular}{@{}L{0.24\linewidth}L{0.34\linewidth}L{0.36\linewidth}@{}}
\toprule
\textbf{Design choice} & \textbf{Motivating observation} & \textbf{Comparison enabled} \\
\midrule
Separate adapters from control logic ($\mathsf{E,T,C}$)
 & A transferred harness improved success on GLM but reduced it on GPT-5.4 \citep{SEAGym}.
 & Change the model adapter with the retry policy fixed, then vary the policy on the same tasks. \\
Version components and log decisions ($\mathsf{L,O,V,G}$)
 & A skill may help as a subroutine and hurt when replayed as a complete procedure \citep{BreakItDown}.
 & Replace only the selected routine and compare the decisions made at the same stage of execution. \\
Isolate development from evaluation ($\mathsf{C,V}$)
 & Improvements during selection can shrink on fresh tasks (F4).
 & Preserve an untouched split and compare both versions after selection has ended. \\
Track adaptation and inference separately (all functions)
 & A small accuracy change can accompany lower token use \citep{AHE}.
 & Compare development costs and per-task savings over the expected deployment period. \\
\bottomrule
\end{tabular}}
\end{table}

\subsection{Reusable Logic and Target-Specific Interfaces}
\label{sec:design-agnostic-vs-specific}

The same package can help one model and hinder another
\citep{AHE,HarnessCompass,SEAGym}. One candidate explanation is that
a change of model alters the usefulness of a particular instruction
\citep{PE2PromptEngineer2023,BattleGollapudi2024}.
Differences in message formats, context limits, and runtime behavior
further complicate the attribution of a transfer failure
\citep{ChenSkVM2026,HarnessDev}. Separating control logic from its
interface makes these dependencies easier to identify.

For example, a recovery procedure can specify the conditions under which
an action is retried \citep{BouzeniaRepairAgent2025}. A model adapter
interprets tool calls and message roles, while an environment adapter maps
file and syntax-tree operations \citep{SWEagent,ZhangAutoCodeRover2024} to
local paths, permissions, and timeouts. Updating the parser to preserve
the original behavior incurs a porting cost ($C_{\mathrm{port}}$).
Revising the retry policy in response to target failures constitutes
adaptation, regardless of where the change is implemented.

\subsection{Component Contracts and Execution Traces}
\label{sec:design-modular}

A lockfile identifies the components used in a run \citep{HELIX}, while
an execution trace records their interaction. Both are relevant when
individually useful edits interfere \citep{AHE,HarnessCompass}. Studies
of reusable subroutines \citep{BreakItDown} and language-specific changes
\citep{YangOneRecipe2026} suggest how to define component boundaries.
Regressions after optimization \citep{HarnessDev} illustrate the need
to associate individual decisions with the components responsible for them.

A verifier illustrates the distinction between its contract and its
observed behavior. The contract specifies permissible state changes,
dependencies, resource limits, and the conditions for retry or rollback.
The trace associates a particular patch and test command with the observed
result and the decision returned to the controller. Distinguishing a
timeout from a failed test, for example, makes it possible to investigate
whether a regression originates in the execution environment or in the
response to a valid test result.

\subsection{Independence of Development and Evaluation}
\label{sec:design-transfer-as-target}

HarnessCompass filters changes tied to individual tasks or repositories
\citep{HarnessCompass}, and HarnessEvolve assesses trajectory quality
\citep{HarnessEvolve}. Both procedures influence which candidates reach
evaluation. Their effectiveness on unseen tasks requires a separate
assessment \citep{RethinkingHE}, and the scope of a cross-benchmark claim
depends on which additional benchmarks are evaluated \citep{AHE}.

Manual edits require the same separation between development and testing
as automated search. Developers can use validation results from each
repository to guide revisions. Once an edit uses information from a final test,
an independent assessment of the revised artifact requires fresh tasks.
Recording the configuration, random seeds, and actual token consumption
alongside each result supports comparison across revisions
(Table~\ref{tab:reporting-checklist}).

\subsection{Adaptation Costs and Deployment Volume}
\label{sec:design-minimize-adaptation}

The relative cost of two harnesses depends on deployment volume. When a
more expensive adaptation procedure maintains accuracy and reduces the
cost per request, Eq.~\eqref{eq:breakeven-horizon} gives the volume at
which inference savings offset the initial expense. Frequent updates
can shorten the period over which those savings accrue.

A comparison under a fixed budget $B_{\mathrm{adapt}}^{\mathrm{alloc}}$
also depends on the updates permitted. Online learning requires explicit
limits on mutable state. A warm start can be compared with a search from
scratch ($\mathcal{H}_{\mathrm{no\text{-}reuse}}$) and a simple retry
strategy under matched budgets \citep{KapoorAgentsThatMatter2024}.
For generator-based approaches, both synthesis and validation contribute
to the adaptation cost. Joint updates to weights and software require
additional model-only and harness-only controls to identify their
respective contributions.

Recording which dependencies needed repair and how much each repair
cost gives developers a basis for estimating the maintenance burden
of reuse at the next release.

\section{Open Challenges and Future Directions}\label{sec:agenda}

Most evaluations tell developers how a harness performed after they
chose a target. A team planning a migration needs an earlier estimate.
It must also anticipate the work required to keep the harness running
and its safeguards effective as interfaces and models change.

\subsection{Prediction Before Deployment}
\label{sec:agenda-predict}\label{sec:predictors}

Transferability estimators such as LEEP and LogME use information
about a model to predict its suitability for a task
\citep{NguyenLEEP2020,YouLogME2021}. Sparse autoencoder features
have also been used to predict model behavior across domains
\citep{SAECrystalBall}. A harness presents an additional difficulty.
Some of its dependencies are visible in the code, while others emerge
only when an executor interacts with a particular environment.

A useful baseline selects the harness that performed best on other
models. In a leave-one-model-out analysis, this rule selected OpenCode
for each of three held-out models \citep[Table~7]{WhenAgentsFail}.
The choice matched the highest reported score for two models and
fell $2.66$ points short on the study's Fit metric for Qwen3.6.
This design measures the cost of choosing among available harnesses.
Predicting the gain from a particular intervention also requires a
reference configuration for each target.

Three candidate signals can be inspected before a target run. The
fraction of tokens free of task identifiers (P1) measures explicit
dependence on repository paths, benchmark names, and instance literals
\citep{HarnessCompass}. The share of logic expressed through code,
schemas, and guards (P2) characterizes how the system enforces a
decision \citep{AHE,PE2PromptEngineer2023,BattleGollapudi2024}.
Dependencies between modules (P4) suggest how easily a component can
be replaced \citep{AHE,HarnessCompass}. None of these features by itself
captures whether the target model will follow a particular instruction.

Two further signals require execution. A small probe can estimate
whether the distribution of reasoning errors, verification failures,
and timeouts persists across models (P3) \citep{ScaffoldEffect}.
A held-out source gain (P5) estimates how much of the improvement
survives selection on the source \citep{RethinkingHE}. How well these five signals predict gains on unseen
source--target pairs remains open.

A prospective comparison could start with the target baseline and
held-out source gain, then measure how much the three static features
improve prediction on unseen model families. A separate comparison
could assess whether the additional predictive value of a ten-task
probe justifies its execution cost. Predictions would be fixed before
access to target test results. Recording the errors at several adaptation
budgets would reveal whether a signal predicts initial compatibility,
the benefit of further development, or both. None of the 21 coded
studies estimates a complete budget response curve for the same transfer.

\subsection{Transfer Across Interfaces and Runtimes}
\label{sec:agenda-beyond-coding}

Twelve of the 21 Tier~1 studies contribute at least one record that
includes coding or terminal tasks. Other work examines workflow search on reasoning tasks \citep{ADAS}, prompt retrieval
across language tasks \citep{UPRISE2023}, memory across text, vision, and
games \citep{KangHCL2026}, and state tracking under real-time constraints
\citep{LiuSGC2026}. The same recovery rule may have different
observational requirements in these settings. Repeated command failures
produce explicit exit codes, whereas repeated clicks in a graphical
interface may leave the visible state unchanged.

Robot manipulation provides a way to separate a change of planner
from a change of interface. On the same 500 RoboTwin episodes,
DeepSeek-V4.1-Flash succeeded on $32.8\%$ with the first harness
and $63.4\%$ with the final one in TinyAstral. The planner weights
were fixed across these versions \citep[Table~1]{TinyAstral}.
Robota-RSI also reports gains after moving a consolidated harness
between models. Moving to LIBERO required changing the adapter,
profile, and tool settings \citep[Tables~4--5]{RobotaRSI}.
In the latter case, recording each change would let an evaluator
compare the smallest port that runs with one optimized for the new
interface.

A study could move a loop detector, a typed action wrapper
\citep{SWEagent,ZhangAutoCodeRover2024}, or a finite-state recovery routine
\citep{BouzeniaRepairAgent2025} between a shell and a desktop
\citep{OSWorld}. Holding the decision logic fixed and recording interface
changes would make the port inspectable. Separate trials could then vary
the action modality ($\mathrm{A5}$), sandbox ($\mathrm{A5}'$), or host
runtime ($\mathrm{A5}''$). For real-time settings, comparisons of inference
budgets should include visual input, action limits, and time to the first
response alongside text tokens.

\subsection{Durability Across Releases}
\label{sec:agenda-evolution}

Maintenance between releases can offset the savings from reuse.
The only populated temporal cell in
Figure~\ref{fig:matrix} concerns forgetting in continual harness learning
\citep{KangHCL2026}. Streaming and drift benchmarks offer ways to vary
the setting over time \citep{wu2024streambench,KeEvoHarnessBench2026}.
Harness Drift studies scaffold variation during training \citep{HarnessDrift},
while HoH and openJiuwen follow repeated optimization without itemizing the
maintenance cost of each iteration \citep{HoH,openJiuwen}. We found no
Tier-1 study that followed a frozen harness through three successive releases
of a frontier model family.

A longitudinal evaluation could compare the frozen harness with its
baseline at each release $\tau_1,\ldots,\tau_K$ before repairs. The initial gain $\gain_t(\tau_1)$ and
the subsequent change in gain per release describe durability. A second,
maintained copy would show how much performance can be restored and at
what cumulative cost
$\sum_{k=1}^K(C_{\mathrm{port}}(\tau_k)+C_{\mathrm{adapt}}(\tau_k))$.
Keeping both histories makes it possible to distinguish a durable artifact
from one sustained by frequent intervention.

\subsection{Preservation of Safeguards}
\label{sec:agenda-safe}

A new model may format a tool call differently while still completing
the task. A guard that parses the old format could then miss a restricted
action. No Tier-1 study directly measures whether permission checks,
verification rules, and resource limits survive a change of model.
Persistent failure profiles \citep{MultiHarnessRL,ScaffoldEffect} and
learned dependencies on a particular scaffold \citep{HarnessDrift} give
reasons to test this possibility. They do not establish a safety violation.

An executable predicate $\psi(\text{trajectory})\in\{0,1\}$ can represent
compliance with a specific rule \citep{AgentReliability}. Applying the
same predicates for verification ($\mathsf{V}$) and governance
($\mathsf{G}$) before and after a model ($\mathrm{A2}$) or runtime
($\mathrm{A5}''$) change would make violations comparable across settings.
Separate estimates for ordinary and adversarial inputs, including successful
runs, would reveal cases in which higher task success coincides with
weaker enforcement.

\section{Conclusion}\label{sec:conclusion}

Two studies of coding agents found that a complete harness retained
an advantage of $3.4$ to $10.1$ percentage points over the initial
configuration on other model families \citep{AHE,HarnessCompass}.
These results support testing the existing harness as a starting
point for migration. Choosing which tools or middleware to retain
requires component ablations on the receiving model. Even for a
complete harness, a gain in one direction can become a loss in the
other \citep{SEAGym,MoHA}.

When developers can afford further search, the record of earlier
experiments may be valuable in its own right. In one study, search
improved the transferred harness in all four domains, yet independent
development yielded higher scores in three. With access to the history
of problems, edits and outcomes and the ability to update it, the
optimizer surpassed independent development in all four \citep{SelfImprovementMemory}.

Fifteen of the 22 target comparisons in the audit evaluate frozen
artifacts. They tell us little about where to spend the next round
of development effort. FT-Eval compares adaptation with independent
development under the same feedback and inference allowances. The
difference on held-out tasks estimates what access to earlier work
contributes at that budget.

{\small
\bibliographystyle{unsrtnat}
\bibliography{references}
}

\clearpage
\appendix
\section{Search Strategy and Inclusion Criteria}\label{app:search-strategy}

This appendix documents the databases, Boolean search queries, coverage
windows, inclusion and exclusion rules, and dual-annotator coding protocol
summarized in \S\ref{sec:literature-collection}.

\subsection{Search sources}\label{app-search-sources}

\begin{itemize}[leftmargin=*]
    \item \textbf{Preprint archives:} arXiv (all subject classes) and OpenReview
    (public tracks of NeurIPS, ICLR, ICML, and TMLR).
    \item \textbf{Peer-reviewed proceedings and journals:} Direct venue checks
    across ACL, EMNLP, NeurIPS (main and Datasets \& Benchmarks tracks), ICML,
    ICLR, and AAAI, complemented by OpenAlex and Semantic Scholar indexing of
    ACM Digital Library and IEEE Xplore software engineering venues (including
    ICSE, FSE, ASE, ISSTA, ACM TOSEM, IEEE TSE, and EMSE).
    \item \textbf{Bibliographic bulk indexes:} OpenAlex, Semantic Scholar bulk
    API, and the ACL Anthology (queried directly across the 2023--2024 segment).
    \item \textbf{Citation snowballing:} One-hop backward and forward citation
    snowballing \citep{WohlinSnowballing2014} via Google Scholar and Semantic
    Scholar from all confirmed Tier-1 studies.
    \item \textbf{Contextual engineering reports (Tier-3 genealogy only):}
    Practitioner technical notes on production scaffolding informed historical
    framing in \S\ref{sec:harness-genealogy} without entering quantitative
    counts.
\end{itemize}

\subsection{Boolean search strings}\label{app-search-strings}

For the 2025--2026 pass, the primary query over titles, abstracts, and indexed
full text was:
\begin{quote}\ttfamily\small\raggedright
(``harness'' OR ``scaffold'' OR ``agent framework'' OR ``agent workflow'' OR
``agent middleware'') AND (``transfer'' OR ``generalization'' OR
``cross-model'' OR ``cross-benchmark'' OR ``cross-domain'' OR
``portability'' OR ``held-out'')
\end{quote}
supplemented by targeted axis queries (\emph{cross-family LLM},
\emph{strong-to-weak agent}, \emph{harness drift}, \emph{harness evolution},
and \emph{model-agnostic scaffold}).

For 2023--2024, we used eighteen phrase queries to capture work
published before the term \emph{harness} became common. Examples include \emph{agent-computer interface},
\emph{agentic workflow}, \emph{agentic workflow generation},
\emph{automated design of agentic systems}, \emph{modular agent search},
\emph{LLM agent architecture search}, \emph{automatic prompt optimization},
\emph{prompt transferability across models}, and \emph{cross-model prompt
transfer}.

\subsection{Search periods and study selection}\label{app-date}

Eligibility for the reporting audit and transfer matrix depends on
the date of first public release, from January~1, 2023 through
September~8, 2026. The interval includes early work on agent interfaces
\citep{Kinniment2023METR,SWEagent} and five Tier~1 studies of workflow
and prompt reuse. We consulted subsequent archival versions of eligible
papers where available.

The paired analysis asks how the conclusion changes when the same
target has two plausible baselines. Through December~20, 2026, we
searched for \emph{harness} and \emph{scaffold} in combination with
terms including \emph{cross-model}, \emph{transfer}, \emph{held-out}
and \emph{adaptation}. The search and candidate lists yielded 24
distinct papers. HarnessCompass also appeared in the reporting audit.
Two studies reported transfers in both directions with initial and
target-specific baselines \citep{SEAGym,MoHA}. A third matched the
number of rounds and proposals across parallel searches
\citep{SelfImprovementMemory}. We retained all directions, ties and
search settings in these panels.

The audit counts papers identified through its own screening process.
The paired analysis counts comparisons within selected studies.
SEAGym was publicly available on June~16, 2026, within the audit
window, but was identified through the search for paired comparisons.
It contributes to Table~\ref{tab:directions} only.

\subsection{Coverage of the reporting audit}\label{app-coverage}

The 2023--2024 searches of OpenAlex, Semantic Scholar, arXiv and the
ACL Anthology, together with citation searches
\citep{WohlinSnowballing2014}, yielded 14,653 distinct records.
The search logs record a shortlist of 111 candidates for manual title
and abstract screening but do not document how the shortlist was
drawn from the full set.
Six studies from this period entered the audit, including five in Tier~1.

For 2025--2026, the two arXiv title queries returned 640 records.
Of the 540 matches for \texttt{ti:harness}, 408 fell within the
review window. The query \texttt{ti:scaffold} returned 100 records.
A separate check of 61 abstracts identified 26 candidates. These
search counts can overlap. Across both periods, we assessed 45
distinct papers in full and retained 35.

The sources differed in coverage. For 2023--2024, we relied on indexes
for coverage of software engineering venues, without separate exports
from ACM Digital Library, IEEE Xplore, or OpenReview
(Section~\ref{sec:threats-to-validity}). The ACL Anthology identified
UPRISE \citep{UPRISE2023}, which the preprint queries missed. Citation
searches identified PromptAgent and the cross-model comparisons in PE2
\citep{PromptAgent2023,PE2PromptEngineer2023}. In a separate check
against nine known studies, the queries retrieved seven. Citation
searches recovered the remaining two, a differential privacy study
with a cross-model prompt test and an unindexed technical report.

\subsection{Inclusion criteria (Tier-1)}\label{app-tier1}

The four criteria below apply at the study level. The individual
records we extracted can describe a control, a diagnostic comparison,
or a target evaluation (Section~\ref{sec:literature-collection}).
\begin{itemize}[leftmargin=*]
    \item \textbf{A1 (Harness intervention):} Explicitly optimizes, ablates, or
    evaluates at least one layer of the seven-layer decomposition
    (\S\ref{sec:what-is-harness}).
    \item \textbf{A2 (Directional shift):} Reports at least one quantitative
    measurement across a declared change in model, family, task, benchmark,
    domain, environment, runtime, or time (\S\ref{sec:across-what}).
    \item \textbf{A3 (Baseline \& configuration):} Discloses source settings and
    a matched target baseline sufficient to compute $\gain$
    (Definition~\ref{def:transfer-gain}).
    \item \textbf{A4 (Archival venue):} Publicly accessible as an arXiv preprint,
    peer-reviewed conference/journal paper, or archival workshop paper.
\end{itemize}

\subsection{Inclusion criteria (Tier-2)}\label{app-tier2}

Tier~2 relaxes criterion A3 alone: studies evaluating harness optimization,
evolution, or cross-setting behavior without a complete source--target--baseline
triple enter the 35-paper reporting audit (\S\ref{sec:evidence-missing}) and
qualitative mechanism analysis (\S\ref{sec:enablers}), without populating Matrix
cells.

\subsection{Exclusion log}\label{app-exclusion}

Of 45 full-text candidates, 10 were excluded:
\begin{itemize}[leftmargin=*]
    \item \textbf{Failed A1 (5 papers):} Classical soft/discrete prompt-tuning
    papers lacking external agent loop or tool structure (retained as Tier-3
    context in \S\ref{sec:related-concepts}).
    \item \textbf{Failed A2 (3 papers):} Two offered purely qualitative transfer
    commentary without numerical deltas; one evaluated 35 sequential harness
    releases while holding $(M,T,E)$ fixed \citep{BenSghaierDontBlame2026},
    constituting within-setting longitudinal evolution rather than cross-setting
    transfer.
    \item \textbf{Failed A4 (2 records):} Non-archival blog notes lacking
    citable technical manuscripts.
\end{itemize}

\subsection{Coding protocol}\label{app-coding-protocol}

The four primary fields in Appendix~\ref{app:coding-schema} distinguish
the artifact, the change in setting, the adaptation regime, and the
target gain. For example, in PE2 we distinguish the two models used
to select prompts from the four used to evaluate them
\citep[Table~8 and Figure~8]{PE2PromptEngineer2023}. Two annotators
coded all 46 Tier~1 records independently. A third reviewer resolved
the two disagreements on the primary fields. We checked other
discrepancies against the papers and their appendices.

For paired comparisons we use published differences where available
and otherwise subtract the reported scores for the same target. In
SEAGym, subtracting separately rounded scores can change the reported
gain by $0.1$~pp \citep[Table~28]{SEAGym}. For parallel searches we
compare scores after the same number of target rounds, keeping model
and dataset changes separate \citep[Tables~5--6]{SelfImprovementMemory}.

\subsection{Landscape scan}\label{app-landscape}

Table~\ref{tab:survey-landscape} compares adjacent surveys and
empirical analyses of source code by the object studied, the organizing
framework, the empirical evidence, and the treatment of transferability
(Section~\ref{sec:related-concepts}).

\section{Complete Evidence Matrix}\label{app:matrix}

Table~\ref{tab:full-matrix} lists 46 records from 21 studies. The
held-out column describes the task split for that record. A dash marks
an inapplicable or unspecified field, including panels without a single
scalar gain. Section~\ref{app-b-aggregation} identifies which records
contribute to the target columns in Figure~\ref{fig:matrix}.

\subsection{All 46 coded measurements}\label{app-b-rows}

\begin{table}[htbp]
\centering
\caption{\textbf{Complete Tier-1 coded evidence matrix (Part 1: Rows 1--24 of 46).}}
\label{tab:full-matrix}
{\scriptsize
\setlength{\tabcolsep}{2.6pt}
\renewcommand{\arraystretch}{1.08}
\begin{tabular}{@{}rL{0.125\linewidth}L{0.15\linewidth}L{0.155\linewidth}L{0.062\linewidth}L{0.072\linewidth}L{0.065\linewidth}L{0.105\linewidth}L{0.058\linewidth}L{0.055\linewidth}@{}}
\toprule
\textbf{\#} & \textbf{Study} & \textbf{Source model} & \textbf{Target model} & \textbf{Obj.} & \textbf{Axis} & \textbf{Regime} & \textbf{Diff.\ (pp/nat.)} & \textbf{Held} & \textbf{Find.} \\
\midrule
1 & AHE & GPT-5.4 high & GPT-5.4 high & L6 & A0 & --- & \textbf{7.3} & no & \\
2 & AHE & GPT-5.4 high & GPT-5.4 high & L3 & A0 & --- & \textbf{2.2} & no & F1 \\
3 & AHE & GPT-5.4 high & GPT-5.4 high & L2 & A0 & --- & \textbf{3.3} & no & F1 \\
4 & AHE & GPT-5.4 high & GPT-5.4 high & L4 & A0 & --- & \textbf{5.6} & no & F1 \\
5 & AHE & GPT-5.4 high & GPT-5.4 high & L1 & A0 & --- & \textbf{$-2.3$} & no & F2 \\
6 & AHE & GPT-5.4 high & GPT-5.4 high & L6 & A4 & Frozen & \textbf{0.4} & yes & F4 \\
7 & AHE & GPT-5.4 high & DeepSeek / Qwen / Gemini & L6 & A2 & Frozen & $+5.1$ to $+10.1$ & no & F1 \\
8 & Meta-Harness & Claude-Haiku-4.5 & Claude-Haiku-4.5 & L6 & A0 & --- & \textbf{10.1} & no & \\
9 & Meta-Harness & GPT-OSS-20B & Four other models & L4 & mixed & Frozen & $+1.6$ to $+8.7$ & yes & F3 \\
10 & Meta-Harness & GPT-OSS-120B & GPT-OSS-120B & L6 & A3 & Frozen & \textbf{2.9} & yes & \\
11 & HarnessX & Claude-Sonnet-4.6 & Claude-Sonnet-4.6 & L6 & A0 & --- & \textbf{11.2} & no & \\
12 & HarnessX & GPT-5.4 & GPT-5.4 & L6 & A0 & --- & \textbf{20.9} & no & F1;F3 \\
13 & HarnessX & Qwen3.5-9B & Qwen3.5-9B & L6 & A0 & --- & \textbf{44.0} & no & F3 \\
14 & HarnessX & Qwen3.5-9B & Qwen3.5-9B & L6 & A0 & --- & \textbf{1.1} & no & \\
15 & HarnessX & mixed & mixed & L6 & A0 & --- & \textbf{14.5} & no & \\
16 & HarnessX & GPT-5.4 & GPT-5.4 & L6 & A0 & --- & \textbf{13.6} & no & \\
17 & HarnessCompass & GPT-5.4 & GPT-5.4 & L6 & A0 & --- & \textbf{12.0} & no & F1 \\
18 & HarnessCompass & GPT-5.4 & Claude-Sonnet-4.6 & L6 & A2 & Frozen & \textbf{3.4} & yes & F1 \\
19 & HarnessCompass & GPT-5.4 & GPT-5.4 & L6 & A0 & --- & \textbf{8.8} & yes & \\
20 & RethinkingHE & GPT-5.4 & GPT-5.4 & L6 & A0 & --- & \textbf{$-5.6$} & no & \\
21 & RethinkingHE & mixed & mixed & L6 & A0 & --- & \textbf{$-0.8$} & no & F4 \\
22 & RethinkingHE & mixed & mixed & L6 & A0 & --- & --- & no & F4 \\
23 & RethinkingHE & GPT-5.4 / Opus-4.6 & Same models & L6 & A0 & --- & \textbf{0.6} & yes & F4 \\
24 & MultiHarnessRL & Qwen3-8B & Qwen3-8B & --- & --- & --- & \textbf{0.25} & yes & F4 \\
\bottomrule
\end{tabular}}
\end{table}

\newpage
\begin{table}[htbp]
\ContinuedFloat
\centering
\caption{\textbf{Complete Tier-1 coded evidence matrix (Part 2: Rows 25--46 of 46).}}
{\scriptsize
\setlength{\tabcolsep}{2.6pt}
\renewcommand{\arraystretch}{1.08}
\begin{tabular}{@{}rL{0.125\linewidth}L{0.15\linewidth}L{0.155\linewidth}L{0.062\linewidth}L{0.072\linewidth}L{0.065\linewidth}L{0.105\linewidth}L{0.058\linewidth}L{0.055\linewidth}@{}}
\toprule
\textbf{\#} & \textbf{Study} & \textbf{Source model} & \textbf{Target model} & \textbf{Obj.} & \textbf{Axis} & \textbf{Regime} & \textbf{Diff.\ (pp/nat.)} & \textbf{Held} & \textbf{Find.} \\
\midrule
25 & MultiHarnessRL & Qwen3-8B & Qwen3-8B & --- & --- & --- & \textbf{0.77} & yes & \\
26 & MultiHarnessRL & Qwen3-8B & Qwen3-8B & --- & --- & --- & --- & yes & F5 \\
27 & ScaffoldEffect & Qwen3.6-Plus & MiniMax-M2.5 & L6 & A2 & Frozen & \textbf{$-8.0$} & n/a & F5 \\
28 & ScaffoldEffect & Qwen / MiniMax & Same models & L6 & A0 & --- & --- & n/a & F5 \\
29 & AI4AI & GPT-5.5 (builder) & GPT-5.4-mini & $G$ & A2* & Regen. & $42.3$ (best) & partial & F3 \\
30 & AI4AI & GPT-family builders & GPT-5.4-mini & $G$ & --- & --- & \textbf{2.0} & partial & \\
31 & AI4AI & Opus-4.7 (builder) & GPT-5.4-mini & $G$ & A2* & Regen. & --- & partial & \\
32 & BreakItDown & 11-model panel & Same models & L4 & A3 & --- & \textbf{$-1.2$} & partial & \\
33 & BreakItDown & 11-model panel & Same models & L4 & A3 & --- & \textbf{1.9} & partial & F1 \\
34 & BreakItDown & 11-model panel & Same models & L4 & A3 & --- & --- & partial & \\
35 & HarnessDev & Non-Gemini execs. & Gemini-3.1-Pro & L6 & A2 & Frozen & --- & partial & \\
36 & HELIX & MiniMax-M2.7-hs & Same model & L6 & A4 & Frozen & \textbf{4.55} & yes & \\
37 & HoH & --- & GPT / DeepSeek / MiniMax & W[L5] & A2+A5$''$ & Frozen & --- & yes & \\
38 & JIT-Agent & Training executors & Six-backbone panel & $G$ & A1/A2 & Regen. & --- & partial & \\
39 & ADAS & GPT-3.5 & GPT-4 & W[L5] & A2 & Frozen & \textbf{14.0} & yes & F1 \\
40 & AFlow & GPT-4o-mini & Claude-3.5-Sonnet & W[L5] & A2 & Frozen & \textbf{4.6} & yes & F1 \\
41 & OneRecipe & DeepSeek-V4 / JS & DeepSeek-V4 / TS & L4+L6 & A3 & Frozen & $\rho=-2.30$ & yes & F5 \\
42 & NoSuperiorHarness & mixed & mixed & L6 & A2+A3 & Frozen & mult.-null & partial & F4 \\
43 & HCL & Frozen backbone & Same model / stream & L6 & A6 & Adapted & forget.\ rate & yes & \\
44 & PE2 & Davinci / PaLM 2-L & Four-model panel & L1 & A2 & Frozen & mixed & yes & F2 \\
45 & EccentricPrompts & Llama-2-13B & Llama-2-70B & L1 & A1 & Frozen & rank-unstab. & partial & F2 \\
46 & UPRISE & GPT-Neo-2.7B & BLOOM-7.1B & L4 & A2+A3 & Frozen & mixed & yes & F2 \\
\bottomrule
\end{tabular}}
\end{table}

\paragraph{Provenance and row-level coding notes.}
\begin{itemize}[leftmargin=*]
    \item \textbf{AHE (rows 1--7; \cite{AHE}, Tables~1--3, Fig.~3):} Rows 1--5
    record $\mathrm{A0}$ component ablations against the $69.7\%$ Terminal-Bench~2
    seed on GPT-5.4-high. Row~6 transfers $H[\mathrm{L6}]$ frozen to SWE-bench
    Verified ($75.6\%$ vs.\ $75.2\%$). Row~7 summarizes three frozen cross-family
    target contrasts on Terminal-Bench~2: DeepSeek-V4-Flash ($+10.1$~pp),
    Qwen3.6-Plus ($+6.3$~pp), and Gemini-3.1-Flash-Lite-Preview ($+5.1$~pp),
    counted as one study when assessing replication.
    \item \textbf{Meta-Harness (rows 8--10; \cite{MetaHarness}, Tables~5--7):}
    Row~8 compares two harnesses on Terminal-Bench~2 (Table~7).
    Row~9 gives the range for the four target models in Table~6.
    The five-model average includes a $3.0$~pp gain on the model used
    for selection. Row~10 compares classification accuracy on nine
    unseen datasets with ACE ($73.1\%$ vs.\ $70.2\%$, Table~5).
    \item \textbf{HarnessX (rows 11--16; \cite{HarnessX}, Tables~4--7):}
    Separate per-setting source evolutions on ALFWorld (rows 11--13),
    $\tau^3$-Bench (row~14), the 15-setting mean (row~15), and GAIA isolation
    (row~16); logged as $\mathrm{A0}$ controls excluded from target-transfer cells.
    \item \textbf{HarnessCompass (rows 17--19; \cite{HarnessCompass},
    Tables~1, 3 and 4):} Row~17 is the 50-task search-set gain ($+12.0$~pp); row~18 is
    frozen GPT-5.4$\to$Claude-Sonnet-4.6 transfer on 450 held-out SWE-bench
    Verified tasks ($+3.4$~pp). The repository losses on \texttt{sphinx}
    and \texttt{pytest} come from the full 500-task breakdown ($+3.8$~pp
    overall). In contrast, row~19 is same-model held-out generalization ($+8.8$~pp).
    \item \textbf{RethinkingHE (rows 20--23; \cite{RethinkingHE}, Tables~1--3):}
    Rows 20--22 compare source search against direct sampling and test-time
    scaling; row~23 averages locked held-out test gains across separately evolved
    Claude-Opus-4.6 ($+1.2$~pp) and GPT-5.4 ($0.0$~pp) runs ($+0.6$~pp mean).
    \item \textbf{Multi-Harness RL (rows 24--26; \cite{MultiHarnessRL}, \S4):}
    Row~24 compares credit assignment across and within harnesses
    ($+0.25$~pp, $95\%$ CI $[-0.48,+1.02]$). Row~25 compares the first
    rule with supervised fine-tuning ($+0.77$~pp). Row~26 records a
    diagnostic. A classifier using the advantage alone identified
    the harness $4.48$~pp above its shuffled-label baseline (Table~9).
    \item \textbf{ScaffoldEffect (rows 27--28; \cite{ScaffoldEffect},
    Tables~2, 4):} Cross-model scaffold contrasts (Goose vs.\ OpenCode: $-2$~pp
    on Qwen3.6-Plus, $-8$~pp on MiniMax-M2.5) and cross-model failure-profile
    stability.
    \item \textbf{AI4AI (rows 29--31).}
    Row~29 uses the reported best gain over the unscaffolded
    GPT-5.4-mini on four theory-of-mind benchmarks
    \citep[Table~1]{AI4AI}. The reported $42.3$~pp differs by
    $0.1$~pp from the difference of the rounded scores. Rows~30
    and~31 compare builder platforms and builders, respectively
    \citep[Figures~7 and~2]{AI4AI}.
    \item \textbf{Break-It-Down, HarnessDev, HELIX, HoH, JIT-Agent (rows 32--38):}
    Skill-granularity replay across 11 models ($-1.2$~pp task-level vs.\
    $+1.9$~pp subroutine-level \citep{BreakItDown}); cross-executor evaluation
    on Gemini-3.1-Pro \citep{HarnessDev}; lockfile transfer from LiveCodeBench
    repair to SWE-bench ($86/110$ vs.\ $81/110$ attempts, $+4.55$~pp
    \citep{HELIX}); multi-backbone/runtime hierarchy panel \citep{HoH}; and
    six-backbone JIT generator panel \citep[Figure~5]{JITAgent}.
    \item \textbf{Workflow comparisons (rows 39--40).}
    On ARC, the best transferred agent on GPT-4 scored $37.0\%$
    against $23.0\%$ for the strongest manual baselines
    \citep[Table~3]{ADAS}. The HumanEval margin of $4.6$~pp uses
    direct generation as the baseline \citep[Table~2]{AFlow}.
    Section~\ref{sec:workflow-selection} reports the results for
    selection on the source model and for a stronger comparator,
    respectively.
    \item \textbf{Complete harnesses (rows 41--43).}
    These records report JavaScript-to-TypeScript retention
    ($\rho=-2.30$) \citep{YangOneRecipe2026}, the comparison of
    30 discovery harnesses after multiplicity correction
    \citep{GuptaNoSuperiorHarness2026}, and forgetting over a
    sequence of tasks \citep{KangHCL2026}.
    \item \textbf{Prompts and retrieval (rows 44--46).}
    PE2 compares prompts optimized for text-davinci-003 and PaLM~2-L
    across four executors \citep[Table~8 and Fig.~8]{PE2PromptEngineer2023}.
    The next record covers system messages evaluated on two Llama-2
    models in a panel that also includes Mistral-7B
    \citep{BattleGollapudi2024}. Row~46 compares retrieval with
    zero-shot prompting on BLOOM-7.1B across all seven task clusters
    \citep[Table~1]{UPRISE2023}. We compare mean scores within each
    cluster because the tasks use different metrics.
\end{itemize}

\subsection{Aggregation rule}\label{app-b-aggregation}

Of the 46 records, 19 are source controls. Rows~24--26 address policy
changes, row~27 compares existing scaffolds, and row~30 varies the
builder platform. These five diagnostic records are excluded from
the target estimates. In the source column, the whole-harness
cell includes five studies reporting numerical contrasts and one
reporting failure signatures (row~28). Its numerical contrasts range
from $-5.6$ to $+44.0$~pp across different baselines. We assign
transfer ratings only to the target columns. The other 22 records supply the observations
shown in Figure~\ref{fig:matrix}. The additional examples discussed
in Appendix~\ref{app:examples} do not enter the calculation.

A cell summarizes an object and a change in deployment conditions.
We count each paper once per cell, even when it reports several
models. For example, row~7 reports three target models and contributes
one study. A panel covering several axes, such as row~38, can appear
in more than one column. The record preserves the original combination
of changes. Assignment to a column does not isolate the causal effect
of that change.

We use $n$ for the number of studies and $n_{\mathrm{sc}}$ for those
with comparable scalar effects in percentage points. The mean
$\bar{\gain}$ uses commensurate outcomes only. We retain separate
estimates when outcomes use different denominators, as in the comparison
of tasks and attempts in rows~6 and~36. The symbols have the following
interpretation.

\begin{itemize}[leftmargin=*,nosep]
\item $\checkmark$ denotes a mean gain of at least 5~pp from at least
three studies with comparable estimates and no contradictory results.
\item $\approx$ denotes a mean gain of at least 2~pp but below 5~pp,
or a gain of at least 2~pp supported by only one or two studies.
\item $\times$ denotes small, null, or conflicting results. Mixed
outcomes take precedence over a positive mean.
\item $\circ$ denotes evidence reported only as a panel or another
quantitative outcome such as forgetting. A dash indicates no coded comparison.
\end{itemize}

\subsection{Eligibility for retention analysis}\label{app-b-retention}

For retention we use the same intervention and baseline at source and
target, with comparable metrics and an independently estimated source
gain satisfying Section~\ref{sec:retention-ratio}. A source-only ablation
cannot supply the denominator for a different intervention. In particular,
the held-out contrast in row~19 and the target contrast in row~18 yield
a descriptive quotient, but the source uncertainty required for a
retention estimate has not been established.

\subsection{Extraction statistics}\label{app-b-stats}

Across all \textbf{46 coded records} from \textbf{21 Tier-1 studies}:
\begin{itemize}[leftmargin=*]
    \item \textbf{Records per study (sum $=46$):} AHE (7), HarnessX (6),
    RethinkingHE (4), Meta-Harness (3), HarnessCompass (3), MultiHarnessRL (3),
    AI4AI (3), Break-It-Down (3), ScaffoldEffect (2), and 1 record each for
    HarnessDev, HELIX, HoH, JIT-Agent, ADAS, AFlow, OneRecipe, NoSuperiorHarness,
    HCL, PE2, EccentricPrompts, and UPRISE.
    \item \textbf{Records per axis code (sum $=46$):} $\mathrm{A0}$ (19),
    $\mathrm{A2}$ (7), $\mathrm{A3}$ (5), unassigned/\allowbreak policy-level (4),
    $\mathrm{A4}$ (2), $\mathrm{A2}^*$ (2), $\mathrm{A2}{+}\mathrm{A3}$ (2),
    $\mathrm{A1}$ (1), mixed panel (1), $\mathrm{A2}{+}\mathrm{A5}''$ (1),
    $\mathrm{A1}/\mathrm{A2}$ (1), and $\mathrm{A6}$ (1).
    \item \textbf{Records per object label (sum $=46$):} $\mathrm{L6}$ (24),
    $\mathrm{L4}$ (6), $G$ (4), $W[\mathrm{L5}]$ (3), $\mathrm{L1}$ (3),
    unassigned/\allowbreak policy-level (3), $\mathrm{L3}$ (1), $\mathrm{L2}$ (1), and
    $\mathrm{L4}{+}\mathrm{L6}$ (1).
    \item \textbf{Adaptation labels.} Of the 16 records labeled frozen,
    row~27 is a diagnostic and 15 are target comparisons. The remaining
    records include three regenerated, one adapted and 26 without a
    regime label. Table~\ref{tab:adaptation-by-object} restricts the
    counts to the 22 target comparisons.
    \item \textbf{Outcome units.} Thirty records report a single
    numerical difference. Rows~7 and~9 give ranges over target
    models. Rows~41--46 report study-specific outcomes or mixed
    results. The other eight records contain no single numerical
    estimate. Each range counts once for its study in
    Table~\ref{tab:coverage}.
\end{itemize}

\section{Detailed Reporting Audit}\label{app:reporting-audit}

We assessed each of the 35 studies on six dimensions
(Section~\ref{sec:evidence-missing}). Each rating reflects what could
be established from the reported design and results. A study can receive
full credit for reporting its configuration even if its intervention
has little effect.

\subsection{Interpreting the reporting score}\label{app-c-aggregate}

We assign two points for full reporting, one for partial reporting and
zero for absent evidence. Across the 210 ratings in Table~\ref{tab:audit-per-paper},
82 are full, 111 partial and 17 absent. The mean is $7.86/12$
(median 8, range 4--12). The 21 Tier~1 studies average $8.33$
(median 8) and the 14 Tier~2 studies average $7.14$ (median 7).
We use these scores to examine the sensitivity of coverage to reporting
requirements (Table~\ref{tab:coverage}). Each study has equal weight
in the matrix regardless of its score.

\subsection{Per-paper detail}\label{app-c-per-paper}

The unit of assessment matters for studies with several experiments.
For example, \citet[Table~5]{BattleGollapudi2024} use distinct questions
to optimize and evaluate prompts. Their ranking of fixed messages in
Table~4 uses nested samples. The study therefore receives full credit
for a held-out evaluation, while the ranking comparison in row~45 of
Appendix~\ref{app:matrix} receives partial credit.

\begin{table}[htbp]
\centering
\caption{\textbf{Reporting by study.} QA sums the six disclosure ratings on a 12-point scale. \textbf{Budget} covers target inference. \textbf{Seeds} concerns variation across independent runs.}
\label{tab:audit-per-paper}
{\scriptsize
\setlength{\tabcolsep}{4.2pt}
\renewcommand{\arraystretch}{1.0}
\begin{tabular}{@{}L{0.34\linewidth}ccccccr@{}}
\toprule
\textbf{Study} & \textbf{Held-out} & \textbf{Model} & \textbf{Benchmark} & \textbf{Budget} & \textbf{Config} & \textbf{Seeds} & \textbf{QA} \\
\midrule
AHE \citep{AHE} & yes & yes & yes & yes & yes & partial & 11 \\
AI4AI \citep{AI4AI} & partial & partial & partial & no & partial & yes & 6 \\
Break-It-Down \citep{BreakItDown} & partial & partial & partial & partial & yes & partial & 7 \\
DREvo \citep{DREvo} & yes & partial & partial & partial & partial & no & 6 \\
EvoTrainer \citep{EvoTrainer} & yes & partial & yes & partial & yes & partial & 9 \\
Harness-IF \citep{HarnessIF} & partial & yes & partial & partial & partial & partial & 7 \\
Harness-R1 \citep{HarnessR1} & yes & yes & partial & partial & yes & yes & 10 \\
HarnessCompass \citep{HarnessCompass} & yes & yes & partial & partial & partial & partial & 8 \\
HarnessDev \citep{HarnessDev} & yes & yes & partial & yes & partial & partial & 9 \\
HarnessDrift \citep{HarnessDrift} & yes & partial & partial & partial & partial & partial & 7 \\
HarnessEvolve \citep{HarnessEvolve} & yes & partial & partial & partial & partial & no & 6 \\
HarnessX \citep{HarnessX} & no & partial & partial & partial & partial & partial & 5 \\
HELIX \citep{HELIX} & yes & no & yes & yes & yes & partial & 9 \\
HoH \citep{HoH} & partial & partial & partial & partial & partial & partial & 6 \\
HSI \citep{HSI} & yes & no & partial & partial & yes & partial & 7 \\
JIT-Agent \citep{JITAgent} & partial & yes & partial & partial & yes & no & 7 \\
LEGO-RL \citep{LEGORL} & partial & partial & no & yes & yes & partial & 7 \\
Meta-Harness \citep{MetaHarness} & yes & yes & yes & partial & yes & partial & 10 \\
Multi-Harness RL \citep{MultiHarnessRL} & yes & yes & yes & yes & yes & yes & 12 \\
openJiuwen \citep{openJiuwen} & partial & partial & partial & no & yes & partial & 6 \\
RethinkingHE \citep{RethinkingHE} & yes & partial & partial & yes & partial & partial & 8 \\
RHI \citep{RHI} & no & partial & no & partial & partial & partial & 4 \\
ScaffoldEffect \citep{ScaffoldEffect} & partial & yes & no & partial & yes & partial & 7 \\
Self-Harness \citep{SelfHarness} & partial & partial & partial & yes & partial & partial & 7 \\
Set-shifting \citep{SetShifting} & partial & yes & partial & yes & yes & partial & 9 \\
ADAS \citep{ADAS} & yes & yes & yes & partial & yes & partial & 10 \\
AFlow \citep{AFlow} & yes & yes & partial & partial & yes & partial & 9 \\
OneRecipe \citep{YangOneRecipe2026} & yes & partial & partial & yes & partial & partial & 8 \\
NoSuperiorHarness \citep{GuptaNoSuperiorHarness2026} & partial & yes & yes & yes & yes & yes & 11 \\
HCL \citep{KangHCL2026} & yes & partial & partial & partial & partial & no & 6 \\
PE2 \citep{PE2PromptEngineer2023} & yes & yes & partial & partial & yes & partial & 9 \\
EccentricPrompts \citep{BattleGollapudi2024} & yes & yes & partial & partial & yes & no & 8 \\
UPRISE \citep{UPRISE2023} & yes & yes & yes & partial & yes & no & 9 \\
EvoHarnessBench \citep{KeEvoHarnessBench2026} & yes & partial & partial & partial & yes & no & 7 \\
PromptAgent \citep{PromptAgent2023} & yes & yes & partial & partial & yes & no & 8 \\
 
\bottomrule
\end{tabular}}
\end{table}

\subsection{Relationship to FT-Eval}\label{app-c-leaderboard}

The audit assesses the evidence available anywhere in a study.
FT-Eval requires the relevant conditions to hold for the same comparison
(Section~\ref{sec:ft-eval-protocol}). AHE reports a held-out evaluation on SWE-bench Verified,
but its cross-model test on Terminal-Bench~2 does not establish a
separate task split. Likewise, a study can compare a fixed panel across
families without selecting a winner on one and deploying it on another.
The reporting audit records the coverage of the panel. Each row in
Appendix~\ref{app:matrix} describes the narrower comparison extracted
from that study.

\subsection{Operational definitions}\label{app-c-definitions}

A full rating requires the evidence specified below. Partial credit
indicates related information that leaves part of the criterion
unresolved. A rating of \texttt{no} means that the study supplies no
qualifying evidence for that dimension.

\begin{itemize}[leftmargin=*]
    \item \textbf{Held-out evaluation.} The study reports results on
    a test split disjoint from search and selection. A separate
    evaluation panel without a clear split, or a split used in
    selection, earns partial credit.
    \item \textbf{Model coverage.} The same artifact or fixed set of
    candidates is evaluated across model families, including a fixed
    intervention tested without prior optimization. Within-family changes,
    separate searches per model and comparisons that also replace the
    runtime receive partial credit.
    \item \textbf{Benchmark coverage.} Evaluation extends to a different
    benchmark family with a shared intervention or candidate panel.
    Disjoint partitions of one benchmark and separate searches on
    different benchmarks earn partial credit.
    \item \textbf{Inference budget.} The target comparison matches the
    inference allowances for $\mathcal{H}_1$ and $\mathcal{H}_0$ within
    $5\%$ or compares performance at a common cost. We award partial credit
    for incomplete resource information, such as a rollout count,
    relative expenditure or a source-only budget.
    A common cap does not imply equal realized expenditure.
    \item \textbf{Configuration.} The paper provides runnable code or
    complete specifications for the relevant prompts, tools, middleware
    and hooks. Incomplete artifacts receive partial credit. The audit
    assesses documented availability without executing the software.
    \item \textbf{Seeds.} The study reports at least three independently randomized
    runs and quantifies variation across runs for the main comparison.
    A single documented run, a mean over repeated attempts without
    dispersion, or a task bootstrap interval earns partial credit.
    Differences among prompts or task groups alone provide no
    evidence of repeated runs.
\end{itemize}

\section{Failure-Mode Catalog}\label{app:failure-catalog}

The seven categories below describe risks to performance or to the
interpretation of a comparison. We distinguish a study that diagnoses a
risk (\texttt{q}) from one that implements a safeguard or limits the
scope of its claim (\texttt{d}). These roles cannot be used to estimate
the frequency of failures. A regression during source development
($\mathrm{A0}$) is also distinct from negative transfer at the target
(Section~\ref{sec:retention-ratio}).

\subsection{AP1. Overfitting to development tasks}\label{app-d-ap1}

After separate search and validation, RethinkingHE reports a mean
gain of $0.6$~pp on 34 held-out tasks \citep{RethinkingHE}. Across
24,000 sealed rollouts, the estimated advantage of cross-harness
credit assignment was $0.25$~pp with a $95\%$ interval of
$[-0.48,+1.02]$~pp \citep{MultiHarnessRL}. Both evaluations reserve
observations that cannot influence selection. Meta-Harness also tests
a retrieval program on four unseen models \citep{MetaHarness}.

\subsection{AP2. Replaying task-specific trajectories}\label{app-d-ap2}

A complete sequence of actions can encode decisions that apply to one
task alone. In Break-It-Down, replaying entire procedures reduced
performance by $1.2$~pp. Reusing subroutines improved it by $1.9$~pp
against a different baseline \citep{BreakItDown}.

\subsection{AP3. Instructions without execution support}\label{app-d-ap3}

In AHE, changing the prompt alone lowered task success from $69.7\%$
to $67.4\%$. With the tools, memory, and middleware also changed,
success reached $77.0\%$ \citep[Table~3]{AHE}. The comparison leaves
open whether the new instructions helped once the tools were available.

\subsection{AP4. Tools tied to a particular task}\label{app-d-ap4}

A branch keyed to a repository name can succeed on familiar tasks
without generalizing to a new project. HarnessCompass screens candidate
changes for task identifiers, repository names, and branches tied to
individual instances \citep{HarnessCompass}. HarnessDev limits its
claims to the domains for which it builds harnesses \citep{HarnessDev}.

\subsection{AP5. Attributing a joint gain to one component}\label{app-d-ap5}

AHE measures what each change contributes in isolation \citep{AHE}.
HarnessCompass develops executable structure and behavioral guidance
separately before reconciling them \citep{HarnessCompass}. HELIX
compares lockfile configurations with the model held fixed
\citep{HELIX}. Testing each component again on the target would help
identify which interactions survive a change of model.

\subsection{AP6. Accumulated context and information leakage}\label{app-d-ap6}

A longer history may preserve information about instances used in
development \citep{RethinkingHE}. Keeping evaluation tasks separate
from search prevents their outcomes from entering that history.

\subsection{AP7. Generalizing from one benchmark}\label{app-d-ap7}

Tests on unseen harnesses and fresh tasks delimit the claims supported
by in-distribution gains \citep{MultiHarnessRL,RethinkingHE}. A change
of dataset \citep{MetaHarness}, language \citep{YangOneRecipe2026},
problem \citep{GuptaNoSuperiorHarness2026}, or task cluster
\citep{UPRISE2023} tests a distinct source of variation.

\subsection{Evidence by study}\label{app-d-matrix}

AHE documents a decline in source accuracy after an isolated prompt
change (AP3). HarnessCompass documents a precaution taken during
selection (AP4). Only the former gives an observed effect size.

The table summarizes these roles across the 21 coded studies.
A \texttt{q} indicates evidence used to diagnose a risk and a
\texttt{d} indicates a documented safeguard or restriction on the
claim. A dash means that we assigned neither role for that category.

\begin{center}
{\footnotesize
\setlength{\tabcolsep}{7pt}
\renewcommand{\arraystretch}{1.16}
\begin{tabular}{@{}lccccccc@{}}
\toprule
\textbf{Tier-1 Study} & \textbf{AP1} & \textbf{AP2} & \textbf{AP3} & \textbf{AP4} & \textbf{AP5} & \textbf{AP6} & \textbf{AP7} \\
\midrule
AHE \citep{AHE} & --- & --- & q & --- & q/d & --- & --- \\
Meta-Harness \citep{MetaHarness} & d & --- & --- & --- & --- & --- & d \\
HarnessX \citep{HarnessX} & --- & --- & --- & --- & --- & --- & --- \\
HarnessCompass \citep{HarnessCompass} & d & --- & --- & d & d & --- & --- \\
RethinkingHE \citep{RethinkingHE} & q/d & --- & --- & --- & --- & q & q \\
Multi-Harness RL \citep{MultiHarnessRL} & q & --- & --- & --- & --- & --- & q \\
ScaffoldEffect \citep{ScaffoldEffect} & --- & --- & --- & --- & --- & --- & --- \\
AI4AI \citep{AI4AI} & --- & --- & --- & --- & --- & --- & --- \\
Break-It-Down \citep{BreakItDown} & --- & q & --- & --- & --- & --- & --- \\
HarnessDev \citep{HarnessDev} & --- & --- & --- & --- & --- & --- & --- \\
HELIX \citep{HELIX} & --- & --- & --- & --- & --- & --- & --- \\
HoH \citep{HoH} & --- & --- & --- & --- & --- & --- & --- \\
JIT-Agent \citep{JITAgent} & --- & --- & --- & --- & --- & --- & --- \\
ADAS \citep{ADAS} & --- & --- & --- & --- & --- & --- & --- \\
AFlow \citep{AFlow} & --- & --- & --- & --- & --- & --- & --- \\
OneRecipe \citep{YangOneRecipe2026} & --- & --- & --- & --- & --- & --- & d \\
NoSuperiorHarness \citep{GuptaNoSuperiorHarness2026} & --- & --- & --- & --- & --- & --- & d \\
HCL \citep{KangHCL2026} & --- & --- & --- & --- & --- & --- & --- \\
PE2 \citep{PE2PromptEngineer2023} & --- & --- & --- & --- & --- & --- & --- \\
EccentricPrompts \citep{BattleGollapudi2024} & --- & --- & --- & --- & --- & --- & --- \\
UPRISE \citep{UPRISE2023} & --- & --- & --- & --- & --- & --- & d \\
\bottomrule
\end{tabular}
}
\end{center}

\clearpage
\section{Coding a Source--Target Comparison}\label{app:coding-schema}

The codebook distinguishes 26 questions about a study and its
experiments (Table~\ref{tab:codebook}). Some have the same answer
for every experiment in a paper. Others, including the object,
the change of setting, and the gain, can differ across experiments.
Appendix~\ref{app:matrix} reports the comparison-level observations.

\begin{table}[htbp]
\centering
\caption{\textbf{Conceptual fields for extracting and interpreting a comparison.}
The four primary fields used for the agreement calculation are marked
with an asterisk.}
\label{tab:codebook}
{\small
\setlength{\tabcolsep}{4pt}
\renewcommand{\arraystretch}{1.16}
\begin{tabular}{@{}L{.105\linewidth}L{.24\linewidth}L{.61\linewidth}@{}}
\toprule
\textbf{Fields} & \textbf{Subject} & \textbf{Information recorded or sought}\\
\midrule
1--5 & Publication & Identifier, title, first author, date of first release, and publication venue or archive.\\
6 & Evidence tier & Study role under the selection criteria in Appendix~\ref{app:search-strategy}.\\
7--8 & Harness & Functional responsibilities open to change and family of implementations the developer can consider.\\
9* & Object & Component, bundle, workflow, complete harness, or procedure whose identity is preserved.\\
10--12 & Source & Model, task and benchmark, and execution environment at development time.\\
13--15 & Target & Corresponding model, task and benchmark, and environment at evaluation time.\\
16* & Change of setting & Individual or combined axes from Table~\ref{tab:transfer-axes}, including the source control $\mathrm{A0}$.\\
17* & Adaptation & Which updates were permitted at the target (Section~\ref{sec:adaptation-regimes}).\\
18--19 & Baseline & Identity of the comparator and its performance in the relevant setting.\\
20, 21* & Effects & Source and target gains separately, preserving the outcome unit when a percentage-point difference is unavailable.\\
22--24 & Resource use & Adaptation and porting costs, inference allowances and consumption, and cost-normalized outcomes where reported.\\
25 & Uncertainty & Independent runs, seed variation, confidence intervals, and paired comparisons.\\
26 & Interpretation & Proposed mechanism, evidence of failures or safeguards, and materials available for reproducing the comparison.\\
\bottomrule
\end{tabular}}
\end{table}

\paragraph{Reading an extracted record.}
Each 15-field record links a comparison to its source paper, models,
intervention, baseline, outcome, test split, and finding.
Appendix~\ref{app:matrix} displays a subset of these fields. Records
from the same study share its identifier and reporting assessment.

For example, rows~2 and~7 both refer to AHE \citep{AHE}. Row~2 compares
middleware on the source model and contributes a source control.
Row~7 evaluates the complete harness on three other models. The range
of gains in row~7 belongs to that complete system. Assigning the range
to the middleware in row~2 would link two different interventions.

\paragraph{Uncertainty in coding.}
Two annotators independently classified the records. A third reviewer
resolved the two disagreements on primary fields. We use \texttt{NR}
for values that could not be recovered exactly, including values
presented only in plots. We retain the original outcome when a single
percentage-point gain would obscure the unit of measurement.

\clearpage
\section{Examples of Transfer Claims in the Conference Literature}
\label{app:examples}

These sixteen conference papers illustrate the distinction in
Section~\ref{sec:transferability-space} between directed comparisons
(D), independent applications of a method (M), and controls or
precursor mechanisms (P). Six papers report directed comparisons
covering seven of the 42 combinations in Table~\ref{tab:harness-space}.

Only ADAS and AFlow also appear in the audit. The examples here include
the ADAS transfer from MGSM to GSM8K and the AFlow evaluation on
DeepSeek-V2.5 \citep{ADAS,AFlow}. The extracted records for these
papers cover ARC and HumanEval with Claude-3.5-Sonnet, respectively
(Appendix~\ref{app:matrix}, rows~39--40). Figure~\ref{fig:matrix}
counts the extracted comparisons. Table~\ref{tab:harness-space} counts
studies illustrating each axis, including additional settings.

\begin{table}[htbp]
\centering
\caption{\textbf{What the conference studies evaluate.} F denotes frozen
reuse, L lightweight updates, R re-optimization, and RG regeneration.}
\label{tab:harness-paper-matrix}
{\scriptsize
\setlength{\tabcolsep}{4pt}
\renewcommand{\arraystretch}{1.12}
\begin{tabular}{@{}L{.225\linewidth}L{.17\linewidth}L{.06\linewidth}L{.48\linewidth}@{}}
\toprule
\textbf{Study} & \textbf{Object / regime} & \textbf{Role} & \textbf{Comparison or mechanism}\\
\midrule
AgentOptimizer \citep{zhang2024agentoptimizer} & $C[\mathrm{L2}{+}\mathrm{L4}]$ / F & D & Functions reused across MATH topics (A3).\\
CodeAct \citep{CodeAct} & $C[\mathrm{L2}{+}\mathrm{L3}]$ & P & Executable Python actions within an agent.\\
SWE-agent \citep{SWEagent} & $C[\mathrm{L2}{+}\mathrm{L3}]$ & P & Interface ablations within a setting.\\
StreamBench \citep{wu2024streambench} & $C[\mathrm{L1}{+}\mathrm{L4}]$ / L & P & Memory updated across ordered tasks (A6).\\
ADAS \citep{ADAS} & $W[\mathrm{L5}]$ / F & D & Graphs reused across models and benchmarks (A1, A2, A4).\\
AFlow \citep{AFlow} & $W[\mathrm{L5}]$ / F & D & GPT-4o-mini workflows run on GPT-4o and DeepSeek (A1, A2).\\
AgentSquare \citep{AgentSquare} & $G$ / R & M & Search repeated across scales and domains (A1, A5).\\
AWM \citep{AgentWorkflowMemory} & $C[\mathrm{L4}]$ / F, L & D & Routines reused across Mind2Web distributions (A4).\\
MaAS \citep{zhang2025maas} & $G\!\to\!W[\mathrm{L5}]$ / RG & D & Supernet reused across models and math splits (A2, A4).\\
MAS-GPT \citep{MASGPT} & $G\!\to\!W[\mathrm{L5}]$ / RG & D & Generator applied to other executors and benchmarks (A2, A4).\\
QLASS \citep{lin2025qlass} & $C[\mathrm{L3}]$ & P & A learned critic guides search in a fixed setting.\\
SE-Agent \citep{guo2025seagent} & $C[\mathrm{L3}]$ & M & Trajectory revision repeated for each model (A2).\\
G-Memory \citep{zhang2025gmemory} & $C[\mathrm{L4}]$ / L & P & Memory ablations within host frameworks.\\
A2Flow \citep{zhao2026a2flow} & $G\!\to\!W[\mathrm{L5}]$ / RG & M & Workflow synthesis in text and embodied domains (A5).\\
DEPO \citep{chen2026depo} & $M$ (fixed $\mathcal{H}$) & P & Preference learning with a fixed ReAct interface.\\
MASS \citep{MASSGoogle2025} & $G$ / R & M & Search repeated across models and domains (A2, A5).\\
\bottomrule
\end{tabular}}
\end{table}

\begin{table}[htbp]
\centering
\caption{\textbf{Number of studies by role and axis.} D2 denotes two
studies with directed comparisons. We exclude source controls and
composite shifts, such as MGSM to DROP in ADAS and HumanEval to MATH
in MaAS. A paper can appear in several columns.}
\label{tab:harness-space}\label{tab:transfer-space}
{\footnotesize
\setlength{\tabcolsep}{6pt}
\begin{tabular}{@{}L{0.42\linewidth}*{6}{c}@{}}
\toprule
\textbf{Transfer object} & $\mathbf{A1}$ & $\mathbf{A2}$ & $\mathbf{A3}$ & $\mathbf{A4}$ & $\mathbf{A5}$ & $\mathbf{A6}$ \\
\midrule
Prompt / instruction ($\mathrm{L0}$--$\mathrm{L1}$) & -- & -- & -- & -- & -- & -- \\
Context / routine memory ($\mathrm{L4}$) & -- & -- & -- & D1 & -- & P1 \\
Tool--skill bundle ($C[\mathrm{L2}{+}\mathrm{L4}]$) & -- & -- & D1 & -- & -- & -- \\
Execution control ($\mathrm{L3}$) & -- & M1 & -- & -- & -- & -- \\
Workflow / architecture ($W[\mathrm{L5}]$) & D2 & D2 & -- & D1 & -- & -- \\
Whole harness ($H[\mathrm{L6}]$) & -- & -- & -- & -- & -- & -- \\
Generation method ($G$) & M1 & D2 / M1 & -- & D2 & M3 & -- \\
\bottomrule
\end{tabular}}
\end{table}

\end{document}